\documentclass[twocolumn, twocolappendix]{aastex7}

\newcommand\latex{La\TeX}
\newcommand\kms{km$\,$s$^{-1}$}
\newcommand\msun{M_\mathrm{\odot}}
\newcommand\her{\mbox{Hercules~II}}
\newcommand\peg{\mbox{Pegasus~VIII}}
\newcommand\ach{\mbox{Achelous}}

\shorttitle{Hercules II, Pegasus VIII, and Achelous}
\shortauthors{Chandra et al.}

\graphicspath{{./}{fig/}}
\begin{document}

\title{Hercules II, Pegasus VIII, and Achelous: \\ Two Ultra-Faint Dwarf Galaxies and a Stellar Stream Revealed by \textit{Gaia} DR4} 

\author[0000-0002-0572-8012]{Vedant Chandra}
\altaffiliation{NASA Hubble Fellow}
\affiliation{MIT Kavli Institute for Astrophysics and Space Research, 70 Vassar St, Cambridge, MA 02139, USA}
\email{vedant.chandra@cfa.harvard.edu}

\author[0000-0003-1697-7062]{William Cerny}
\affiliation{Department of Astronomy, Yale University, New Haven, CT 06520, USA}
\email{william.cerny@yale.edu}

\author[0000-0003-3997-5705]{Rohan P. Naidu}
\affiliation{Institute for Astronomy, University of Hawai`i, 2680 Woodlawn Drive, Honolulu, HI 96822, USA}
\email{rnaidu@hawaii.edu}

\author[0000-0002-1590-8551]{Charlie~Conroy}
\affiliation{Center for Astrophysics $\mid$ Harvard \& Smithsonian, 60 Garden St, Cambridge, MA 02138, USA}
\email{cconroy@cfa.harvard.edu}

\author[0000-0002-7007-9725]{Marla Geha}
\affiliation{Department of Astronomy, Yale University, New Haven, CT 06520, USA}
\email{marla.geha@yale.edu}

\author[0000-0003-2229-011X]{Risa~H.~Wechsler}
\affiliation{Kavli Institute for Particle Astrophysics and Cosmology, Stanford University, Stanford, CA 94305, USA}
\affiliation{Department of Physics, Stanford University, Stanford, CA 94305, USA}
\affiliation{SLAC National Accelerator Laboratory, Menlo Park, CA 94025, USA}
\email{rwechsler@stanford.edu}

\author[0000-0002-1617-8917]{Phillip~A.~Cargile}
\affiliation{Center for Astrophysics $\mid$ Harvard \& Smithsonian, 60 Garden St, Cambridge, MA 02138, USA}
\email{pcargile@cfa.harvard.edu}

\author[0000-0002-4863-8842]{Alexander~P.~Ji}
\affiliation{Department of Astronomy \& Astrophysics, University of Chicago, 5640 S Ellis Avenue, Chicago, IL 60637, USA}
\affiliation{Kavli Institute for Cosmological Physics, University of Chicago, Chicago, IL 60637, USA}
\affiliation{NSF-Simons AI Institute for the Sky (SkAI), 172 E. Chestnut St., Chicago, IL 60611, USA}
\email{alexji@uchicago.edu}

\author[0000-0002-7846-9787]{Ana~Bonaca}
\affiliation{The Observatories of the Carnegie Institution for Science, 813 Santa Barbara Street, Pasadena, CA 91101, USA}
\email{abonaca@carnegiescience.edu}

\author[0000-0003-2806-1414]{Lina Necib}
\affiliation{Department of Physics, MIT, Cambridge, MA 02139, USA}
\affiliation{MIT Kavli Institute for Astrophysics and Space Research, 70 Vassar St, Cambridge, MA 02139, USA}
\email{lnecib@mit.edu}

\author[0000-0001-8042-5794]{Jacob Nibauer}
\affiliation{Center for Astrophysics $\mid$ Harvard \& Smithsonian, 60 Garden St, Cambridge, MA 02138, USA}
\affiliation{The NSF AI Institute for Artificial Intelligence and Fundamental Interactions, MIT, Cambridge, MA 02139, USA}
\email{jnibauer@cfa.harvard.edu}

\correspondingauthor{Vedant Chandra}
\email{chandra@mit.edu}

\begin{abstract}

\noindent
Satellite galaxies and stellar streams encode an archaeological record of the Milky Way's merger history and enable measurements of dark matter substructure around our Galaxy.
We use astrometry and low-resolution spectroscopy from \textit{Gaia} DR4 to identify luminous red giant stars in the distant halo, and search for comoving substructures around them. 
In addition to recovering numerous known satellites and streams, we discover and characterize three previously unknown systems. 
Hercules~II ($M_V =-2.9$, $r_\mathrm{1/2} = 43$~pc, $d_\odot = 99$~kpc, [Fe/H]~$=-2.7$) and Pegasus~VIII ($M_V = -2.2$, $r_\mathrm{1/2} = 51$~pc, $d_\odot = 59$~kpc, [Fe/H]~$=-2.8$) are the first ultra-faint dwarf galaxy candidates confidently discovered with \textit{Gaia}, with Pegasus~VIII being among the most diffuse Milky Way satellites known.
These candidates each host comoving members in \textit{Gaia}, isochrone-filtered spatial overdensities in deep imaging from the Legacy Surveys, and spectroscopic members from public wide-field surveys. 
Achelous is a stellar stream ($M_V = -4.5$, $24^\circ$ long, $0.2^\circ$ wide, $d_\odot = 17$~kpc, [Fe/H]~$=-1.7$) on a highly retrograde orbit, and is likely the disrupted remnant of an accreted globular cluster. 
Since only a minority of faint dwarf galaxies host red giants luminous enough to be detected by our search, our discoveries suggest that the census of ultra-faint satellites within $150$~kpc remains incomplete, and demonstrate the ability of \textit{Gaia} data to unveil diffuse stellar systems lurking in the Galactic outskirts.

\end{abstract}

% \keywords{}

\section{Introduction} \label{sec:intro}
\setcounter{footnote}{0}
The Milky Way (MW) hosts a wide variety of substructures in its stellar halo, relics of past and present merger events with other galaxies \citep[e.g.,][]{Helmi1999, Bullock2005, Helmi2008, Helmi2020, Naidu2020}.
Ancient merger events with dwarf galaxies that were tidally disrupted by the MW are expected to be phase-mixed across the sky, but can be reconstructed by analyzing the dynamical and chemical properties of stars \citep[e.g.,][]{Helmi1999b, Belokurov2013b,  Naidu2020, Myeong2019, Nibauer2026}. 
Dwarf galaxies and star clusters that began disrupting more recently are visible as extended stellar streams enshrouding the MW \citep[e.g.,][]{Majewski2003, Grillmair2006, Shipp2018, Ibata2019, Ibata2021, Bonaca2020c, Bonaca2025}. 
Finally, the MW hosts dozens of still-intact dwarf galaxies and accreted star clusters that dot its stellar halo \citep[e.g.,][]{McConnachie2012, Simon2019, 2024MNRAS.528.3198B, Pace2025, Cerny2026a}. 

Satellite dwarf galaxies around the MW have traditionally been found using deep photometric imaging surveys by searching for overdensities of stars whose colors are consistent with a single isochrone \citep[e.g.,][]{Irwin1990sxt, Belokurov2007, Bechtol2015, Cerny2023}. 
Although these searches are expected to be revolutionized with data from the Vera Rubin Observatory \citep{Ivezic2019, Tsiane2025, Cerny2026} and the Euclid space telescope \citep{Euclid2025, EuclidCollaboration2026}, they are most sensitive to compact systems with high surface brightness, and may consequently miss more diffuse satellites \citep{Koposov2008, Bullock2010, Drlica-Wagner2020}. 

The discovery of fainter, more extended systems can be greatly enhanced by utilizing kinematic information like proper motions (PMs) and radial velocities (RVs), which can effectively pick out co-moving stars that belong to a coherent structure. 
Such kinematic search techniques have already proved useful to discover numerous stellar streams around the MW \citep{Malhan2018, Ibata2021, Chandra2022, Aganze2025, Ferguson2026, Shipp2026}.
Co-moving RR Lyrae (RRL) stars from \textit{Gaia} DR2 were used to discover the most diffuse MW satellite galaxy known to date, Antlia~II \citep{Torrealba2019}.
Numerous distant star clusters have been identified through searches in \textit{Gaia} data \citep{Antoja2015, Koposov2017, Torrealba2019b, Buck2026}. 
\cite{DarraghFord2021} searched for dwarf galaxy candidates in \textit{Gaia} DR2, presenting $232$ candidates, one of which was subsequently independently discovered in photometric imaging surveys as the ultra-faint galaxy Bo\"otes~V \citep{Cerny2023, Smith2023}. 
No ultra-faint ($M_V \gtrsim -7.7$; \citealt{Simon2019}) dwarf galaxies have thus far been uniquely discovered and confirmed with \textit{Gaia} data. 

This work presents first results from a kinematic search for MW substructures in the latest DR4 data release from the \textit{Gaia} observatory \citep{GaiaCollaboration2016, GaiaDR4}. 
In addition to precise parallaxes and proper motions, \textit{Gaia} DR4 delivers low-resolution `XP' spectra that can be used to measure the fundamental properties of stars, identify distant red giants, and map the outer halo of the MW \citep[e.g.,][]{DeAngeli2022, Andrae2023, Chandra2023b, Viswanathan2025, Nibauer2026}. 
We search for comoving structures around distant, luminous red giant stars identified with \textit{Gaia} data, discovering three new candidate structures around the MW: two ultra-faint dwarf galaxy candidates (\her%
{}\footnote{This galaxy is the second to be discovered in the constellation Hercules. The original Hercules dwarf galaxy is substantially more massive and was originally discovered in imaging from the Sloan Digital Sky Survey \citep{Belokurov2007}.}%
and \peg{}%
\footnote{Existing dwarf satellites in Pegasus are split between the Milky Way and Andromeda. Although they do not appear to be associated in the original myths, the winged horse Pegasus is the best friend of the titular hero in the 1997 Disney film \textit{Hercules}.}%
) and a stellar stream (\ach{}%
\footnote{Named for the Achelous River in western Greece, following the convention of naming stellar streams after rivers on Earth. In Greek mythology, the hero Hercules wrestles with and eventually defeats the shape-shifting river god Achelous, who is the grandson of \textit{Gaia} \citep{Ovid_Met, Hesiod_Theog}. It is pronounced ``ah-kheh-loh-os'' in Greek, ``ack-ell-us'' in a hurry.}). 

Our search is summarized in $\S$\ref{sec:search}, the dwarf galaxy candidates are presented in $\S$\ref{sec:her}--\ref{sec:peg}, and the stellar stream is presented in $\S$\ref{sec:ach}. 
We contextualize and discuss our findings in $\S$\ref{sec:discuss}, and present our conclusions in $\S$\ref{sec:conclude}. 

\section{Search for Structures in Gaia DR4}\label{sec:search}

\subsection{Data}

We begin with a sample of luminous red giant branch (RGB) stars selected using astrometry and low-resolution `XP' spectroscopy from \textit{Gaia} DR4 \citep{GaiaCollaboration2016, GaiaDR4}. 
The construction of this sample is similar to that described in \cite{Nibauer2026}, which is itself based on methods described in \cite{Andrae2023}, \cite{Chandra2023b}, and \cite{Chandra2025}.
Briefly, a color-dependent parallax cut determined with MIST isochrones \citep{Choi2016, Dotter2016, Dotter2026} is used to select stars with absolute magnitudes $M_\mathrm{G} < 3$ that are consistent with being RGB stars. 
Synthetic photometry is calculated using \textit{Gaia} DR4 XP spectra \citep{dr4xpphot} in several medium and narrow bands, and corrected for extinction using the \cite{Schlegel1998} dustmaps calibrated by \cite{Schlafly2011}. 
Infrared photometry from CatWISE is used to augment the dataset wherever available \citep{Eisenhardt2020}. 
A gradient-boosted tree `XGBoost' model \citep{ChenG} is used to infer stellar temperatures, surface gravities, and metallicities from the full feature set of photometric colors, trained on data from the H3 Survey \citep{Conroy2019b} and APOGEE DR17 \citep{Majewski2017, Abdurro'uf2022}. 
Spectro-photometric distances are inferred with a model similar to that of \cite{Hogg2019}, combining a linear model with a small neural network to predict the absolute magnitude of each star.
This model is trained on $1$~million randomly-selected field giants with measured \textit{Gaia} DR4 parallaxes and $7000$ members of star clusters and dwarf galaxies. 

When following up and characterizing candidate structures, we query and use deep $g \lesssim 23.5$ photometry from the Legacy Imaging Surveys (LS; \citealt{Zou2017, Dey2019}), and the Pan-STARRS RR Lyrae catalog \citep{Chambers2016, Sesar2017}. 
All photometry is de-reddened using the dust maps of \cite{Schlegel1998}, re-normalized by \cite{Schlafly2011}. 
We also cross-match candidates to a combined catalog of RV and metallicity measurements from public spectroscopic surveys: \textit{Gaia} DR4 RVS \citep{GaiaDR4, Sartoretti2026}, DESI DR1 \citep{DESICollaboration2026, Koposov2026}, SEGUE \citep{Lee2008, Yanny2009}, LAMOST \citep{Cui2012, Zhao2012}, and H3 \citep{Conroy2019b}.

Throughout this work we assume a solar Galactocentric distance $R_0=8.122$\,kpc \citep{GRAVITY2018}, height
$z_\odot=20.8$\,pc \citep{Bennett2019} and velocity
${v}_\odot=(12.9, 245.6, 7.78)$\,\kms\ \citep{Drimmel2018}.
All orbits and stream tracks are calculated using the \texttt{agama} package in Python \citep{Vasiliev2019}.
We adopt a fiducial gravitational potential for the MW using the \texttt{MilkyWayPotential2022} from \cite{gala}, adding a $1.5 \times 10^{11}\,M_\odot$ LMC \citep{Besla2007, Kallivayalil2013, Erkal2019a, Shipp2021} as a truncated \cite{Navarro1997} halo. 
The trajectory of the LMC is calculated by integrating the present-day coordinates of the LMC \citep{VanDerMarel2014, Pietrzynski2019, Luri2021} with \cite{Chandrasekhar1943} dynamical friction in \texttt{agama}, producing a time-varying MW+LMC potential. 

\subsection{Search Methodology}

\begin{figure}
    \centering
    \includegraphics[width=\linewidth]{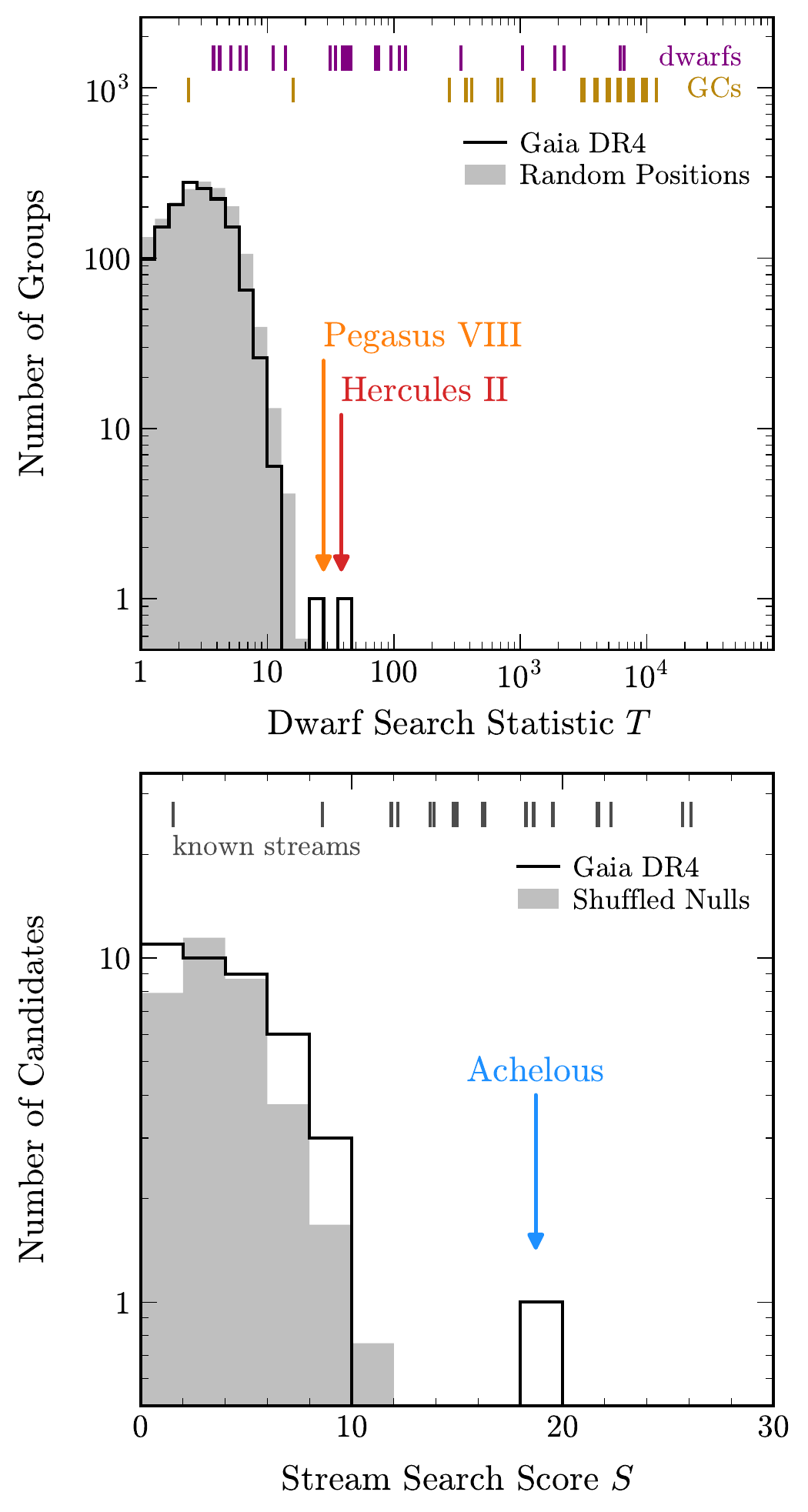}
    \caption{\textbf{Search for comoving structures around luminous giants in \textit{Gaia} DR4.} The distribution of search test statistics is shown for the dwarf (top) and stream (bottom) methodologies. Values for known structures are shown along the upper axes. Three new structures have larger test statistics than the bulk of the null detections and are presented in this work.}
    \label{fig:search}
\end{figure}

With our catalog of distant \textit{Gaia} XP RGB stars in-hand, we use these stars as `seeds' to perform a search for stellar substructures in the Galactic outskirts. 
We use two complementary search techniques, optimized to find dwarf galaxies and stellar streams respectively. 

For the dwarf galaxy search, we query the \textit{Gaia} DR4 dataset around each seed RGB for stars down to $G < 20.5$ that have similar proper motions and lie near the same isochrone. 
These selected stars are counted around the seed giant in a $3^\prime$ aperture, and compared to background counts from a larger annulus. 
This results in a test statistic $T$ that quantifies the Poisson log-likelihood ratio of an excess of source counts above the background field. 
To calibrate the expected false-alarm rate, $50$ random sky positions are sampled at the same Galactic latitude $b$ for each candidate and subjected to the same algorithm, producing a distribution of excess counts from `null' fields. 
Promising candidates are those whose excess counts lie above those of the null fields (top panel of Figure~\ref{fig:search}). 

To identify stellar streams, we search for groups of \textit{Gaia} XP giants that plausibly lie along the same orbital track, although we do not directly calculate the orbit in any assumed potential. 
This method is inspired by past searches like \texttt{STREAMFINDER} \citep{Malhan2018, Ibata2021} and \texttt{Via Machinae} \citep{Shih2022, Shih2024, Hallin2025}.
For each XP RGB star in our catalog, we calculate the great-circle track that is aligned with its solar-reflex-corrected proper motion, and search for other RGB stars along that track that have similar proper motions, distances, metallicities, and (where available) RVs. 
Each giant consequently receives a likelihood ratio score that quantifies an excess of `along-track' neighbors with shared properties, compared to the field population.
Seeds with high scores are spatially linked together with a friends-of-friends algorithm \citep[e.g.,][]{Huchra1982}, forming candidate stream tracks composed of \textit{Gaia} XP giants from our catalog, with each structure's combined score being the sum of its seed members. 

Next, the excess number of PM-selected and CMD-selected (with a metal-poor MIST isochrone) \textit{Gaia} members down to $G < 20.5$ is compared to side-band regions, producing an excess significance score of faint stars above the background. 
Both these scores (the XP seed score and the faint star excess score) are converted into empirical $p$-values by running $50$ null datasets --- whose proper motions, metallicities, and RVs are shuffled while retaining sky positions, destroying real co-moving groups --- through the same stream-detection pipeline, generating $\approx 2400$ null `detections' against which the real detections are ranked.
Twice the negative sum of these empirical (log) $p$-values \citep{fisher1925statistical} is adopted as our stream search statistic $S$ for each candidate structure (bottom panel of Figure~\ref{fig:search}).

Despite their simplicity, we find that these search techniques are quite efficient at identifying distant MW substructures. 
The test statistics of known systems drawn from the compilations of \cite{Pace2025} and \cite{Bonaca2025} are shown along the top axes in Figure~\ref{fig:search}. 
The dwarf search unambiguously recovers almost every classical dwarf and bright outer halo globular cluster, in addition to Crater II and several ultrafaint dwarf galaxies: Car II, UMa II, Coma, UMa I, Ret II, Eri IV, and Hor 1 \citep{Pace2025}. 
At lower confidence, fainter systems like Segue 2, Cen I, and Boo III are recovered, as is the recently-discovered Virgo IV galaxy \citep{Wechsler2026}. 
The search naturally fails to recover faint and/or distant systems that lack a seed RGB star in the first place. 
Once known objects are removed, the distribution of search statistics is similar to that of the nulls, except for two candidate structures  (top panel of Figure~\ref{fig:search}). 
Our analysis of these candidate dwarf galaxies --- \her{} and \peg{} --- is presented in $\S$\ref{sec:her}--\ref{sec:peg}. 

The stellar stream search similarly yields a large number of known streams around the Milky Way, compared to the existing catalogs from \cite{Mateu2022} and \cite{Bonaca2025}. 
Streams recovered at high significance include GD-1, ATLAS-Aliqa Uma, Orphan-Chenab, Indus, C-19, Gaia-10, Jhelum, Cetus-Palca, Pal 5, and Jet. 
Several other candidates overlap spatially and kinematically with the disk or the Sagittarius Stream, and are conservatively excluded. 
Once known streams and unreliable regions are removed, one linked structure stands out in the distribution of search statistics (bottom panel of Figure~\ref{fig:search}), containing 35 seed \textit{Gaia} DR4 XP giants at $d_\odot\approx 17$~kpc.
This candidate stellar stream --- Achelous --- is presented in $\S$\ref{sec:ach}.

\begin{figure}
    \centering
    \includegraphics[width=\linewidth]{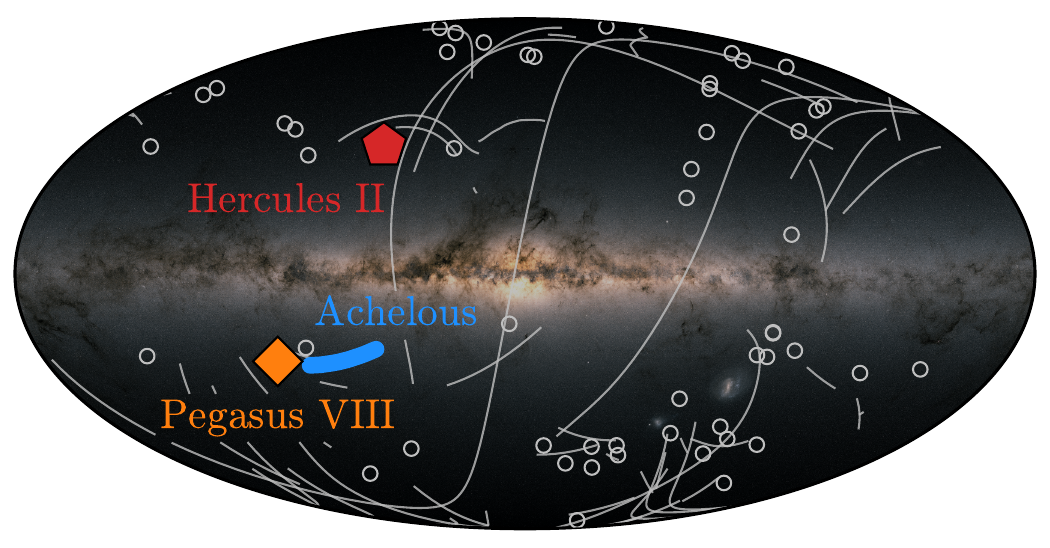}
    \caption{\textbf{Sky positions of the three discoveries presented in this work.} The background color image is based on \textit{Gaia} data, and the locations of known dwarf galaxies and stellar streams beyond $r > 15$~kpc are shown. 
    }
    \label{fig:sky}
\end{figure}

\begin{deluxetable}{lccc}
\tabletypesize{\footnotesize}
\tabcolsep=2pt
\tablewidth{0pt}
\tablecaption{Properties of Hercules II, Pegasus VIII, and Achelous. \label{tab:all}}
\tablehead{\colhead{Parameter} & \colhead{Hercules II} & \colhead{Pegasus VIII} & \colhead{Achelous}}
\startdata
$\alpha_{2000}$ [deg] & $254.127\pm0.006$ & $341.381\pm0.008$ & $\approx320$ \\
$\delta_{2000}$ [deg] & $34.953\pm0.007$ & $30.033\pm0.008$ & $\approx14$ \\
$r_h$ [arcmin] & $1.5\pm0.4$ & $3.0\pm0.8$ & \nodata\tablenotemark{a} \\
$r_{1/2}$ [pc] & $43\pm12$ & $51\pm14$ & \nodata\tablenotemark{a} \\
$\epsilon$ & $<0.67$ & $<0.52$ & \nodata\tablenotemark{a} \\
$(m-M)_0$ [mag] & $20.0\pm0.2$ & $18.8\pm0.2$ & $16.1\pm0.1$ \\
Length [deg/kpc] & \nodata\tablenotemark{a} & \nodata\tablenotemark{a} & $24$ / $7.6$ \\
Width [deg/pc] & \nodata\tablenotemark{a} & \nodata\tablenotemark{a} & $0.19$ / $56$ \\
$D_\odot$ [kpc] & $99\pm5$ & $59\pm5$ & $16.7\pm0.5$ \\
$M_V$ [mag] & $-2.9\pm0.5$ & $-2.2\pm0.6$ & $-4.5\pm0.1$ \\
$M_\star$ [$\msun$] & $2600\pm1100$ & $1300^{+1000}_{-500}$ & $10700\pm1000$ \\
$E(B-V)$ [mag] & $0.018$ & $0.062$ & $0.053$ \\
$\overline{[{\rm Fe/H}]}$ [dex] & $-2.7\pm0.1$ & $-2.8\pm0.2$ & $-1.7\pm0.1$ \\
$\mu_{\alpha*}$ [mas\,yr$^{-1}$] & $-0.385\pm0.021$ & $0.101\pm0.026$ & $2.116\pm0.013$ \\
$\mu_{\delta}$ [mas\,yr$^{-1}$] & $-0.079\pm0.022$ & $-0.638\pm0.027$ & $-0.297\pm0.013$ \\
$v_{\rm hel}$ [km\,s$^{-1}$] & $-226\pm3$ & $-224\pm15$ & $-268\pm2$ \\
$r_{\rm GC}$ [kpc] & $96\pm5$ & $59\pm5$ & $15.6\pm0.4$ \\
$r_{\rm peri}$ [kpc] & $12\pm4$ & $25\pm8$ & $12.0\pm0.7$ \\
$r_{\rm apo}$ [kpc] & $103\pm6$ & $61\pm6$ & $16.7\pm0.5$
\enddata
\tablecomments{Medians with 16--84\% intervals. $r_h$, $r_{1/2}$: azimuthally averaged angular and physical half-light radii; $\epsilon$: ellipticity (95\% upper limits); Length: extent of the $P>0.9$ members (3D along the track); $M_\star=2L_V$; $\overline{[{\rm Fe/H}]}$: inverse-variance mean of the members. Errors on $(m-M)_0$ and $\overline{[{\rm Fe/H}]}$ include systematics in quadrature; proper-motion errors are statistical only.}
\tablenotetext{a}{Not applicable or unconstrained.}
\end{deluxetable}

The three candidate systems presented in this work are shown on the \textit{Gaia} map of the sky in Figure~\ref{fig:sky}, with known dwarf galaxies and distant stellar streams shown for comparison. 
The structural properties of these systems (whose derivations are described in $\S$\ref{sec:discovery}) are summarized in Table~\ref{tab:all}. 

\section{A Hero, A Horse, and a River}\label{sec:discovery}

\subsection{Hercules II}\label{sec:her}

\begin{figure*}
    \centering
    \includegraphics[width=\linewidth]{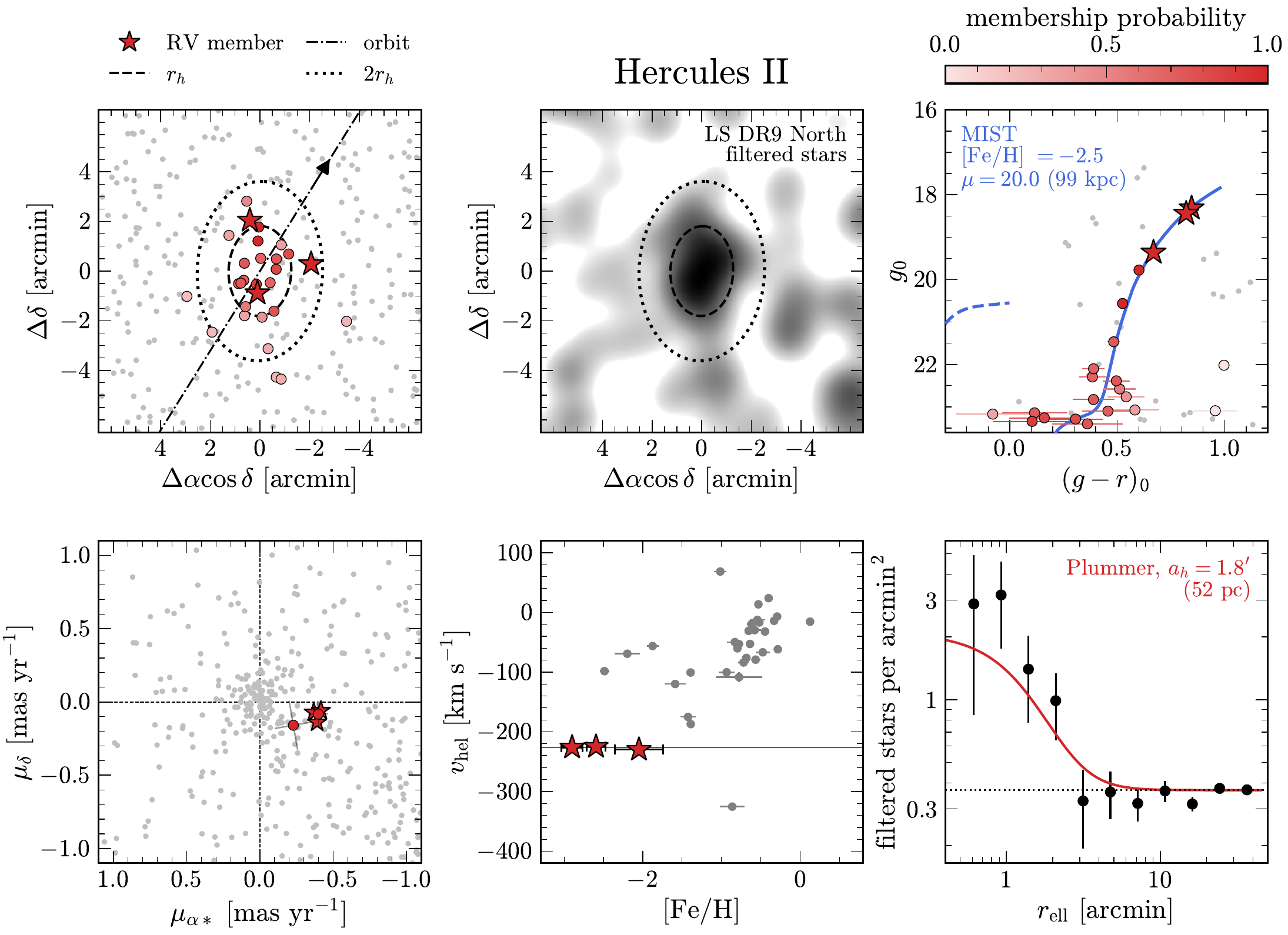}
    \caption{\textbf{Discovery and structure of \her.} 
    \textbf{Top left:} Spatial distribution of stars colored by their membership probability $P_\mathrm{mem}$. Outlined sources have a total $P_\mathrm{mem} > 0.2$, stars indicate RV members, and other stars are shown in grey. 
    Half-light radii are drawn with the posterior median structural parameters, although the ellipticity is formally unresolved and reported as an upper limit.
    %Three members with DESI radial velocities are shown as stars; the brightest is the \textit{Gaia} XP giant that revealed the system. Fitted radii and systemic orbit are indicated.
    \textbf{Top middle:} Spatial density of stars that pass the isochrone selection, smoothed with a $\sigma=r_h/2$ Gaussian kernel. Foreground stars are removed with \textit{Gaia} astrometry where available. 
    \textbf{Top right:} Color-magnitude diagram from the Legacy Surveys. Outlined stars have a spatial and PM-only $P_\mathrm{mem}  >0.2$, demonstrating that stars selected without any CMD information cluster around the population's isochrone.
    \textbf{Bottom left:} \textit{Gaia} proper motions of member stars, with isochrone-selected stars from the background annulus shown in grey.
    Error bars indicate the $1\sigma$ uncertainties along the principal axes of the \textit{Gaia} PM covariance. 
    \textbf{Bottom middle:} Radial velocities and metallicities of DESI DR1 stars within 15$^\prime$, with the three members highlighted. 
    \textbf{Bottom right:} Isochrone-filtered spatial density of LS stars as a function of elliptical radius, with the best-fitting Plummer profile indicated. Note that the profile fit is performed with the full un-binned likelihood, and the binned data are shown here for visualization only. 
    }
    \label{fig:her}
\end{figure*}

The most prominent candidate structure from our search hosts a single metal-poor \textit{Gaia} DR4 XP giant at $d_\odot\approx 100$~kpc in the constellation Hercules.
This star --- along with two fainter neighbors within $3^{\prime}$ --- fortuitously has existing spectroscopy from the DESI Survey \citep{DESICollaboration2016, Cooper2023, DESICollaboration2026, Koposov2026}. 
All three of these stars are metal-poor and have near-identical RVs from DESI (Figure~\ref{fig:herspec} in Appendix~\ref{sec:spectra}), which immediately raised the significance of this structure and motivated a more detailed follow-up. 
This section presents the analysis of this candidate dwarf galaxy, which we tentatively name \her. 

Figure~\ref{fig:her} summarizes the discovery and structural analysis of \her. 
We build a Poisson mixture model to quantify the membership probability of any given star based on its association spatially, in proper motions, and on the CMD \citep[e.g.,][]{Bechtol2015, DrlicaWagner2015, Martin2016, Pace2019}.
The satellite term of this model consists of an elliptical Plummer spatial profile and a Gaussian distribution in color around the isochrone on the CMD with an intrinsic kernel of $0.05$~mag, convolved by the per-star color uncertainties in the fit.
The CMD model uses a [Fe/H]~$=-2.5$, $\alpha=0.4$, $12.6$~Gyr MIST isochrone \citep{Choi2016, Dotter2016, Dotter2026} that is weighted by a \cite{Kroupa2001} IMF. 
Proper motions are modeled as a Gaussian distribution around the systemic PM with an intrinsic dispersion of 10~\kms{}, convolved with each star's reported PM covariance matrix from \textit{Gaia}. 
The background term in each of these spaces is computed by calculating the kernel density estimate of stars in a $20^{\prime}$--$60^{\prime}$ annulus around the system. 

For a given set of structural parameters, each star consequently receives a Poisson mixture likelihood from the source and background terms. 
The free structural parameters are the total number of visible stars in the system, the centroid, ellipticity, orientation, and radius of the Plummer spatial model, the mean proper motion of the system, and the distance modulus. 
The best-fitting structural parameters (and their uncertainties) are estimated by maximizing the joint likelihood of all stars within $15^{\prime}$ of the source with a Markov Chain Monte Carlo sampler, adopting flat priors on all parameters \citep{Goodman2010}. 
The full catalog \textit{Gaia} stars with high membership probability is presented in Appendix~\ref{sec:members}. 

The bottom-middle panel of Figure~\ref{fig:her} showcases the three DESI DR1 members that raised the significance of this structure: all are metal-poor with [Fe/H]~$< -2$ and have RVs within $5$~\kms{} of each other.
Randomly sampling field [Fe/H]~$< -1$ halo stars from the \textit{Gaia} XP catalog with a Gaussian KDE, the probability of two field stars having RVs within a $5$~\kms{} span of the \textit{Gaia} XP member is $\approx 0.1\%$. 
The low metallicity reported in DESI further differentiates this structure from the field halo. 
Furthermore, a search in the broader \textit{Gaia} catalog yields two more stars with PMs consistent with the RV members, both of which lie precisely along the RGB isochrone implied by the RV members. 

Deeper photometry from the Legacy Surveys reveals numerous additional lower RGB members. 
The top-right panel of Figure~\ref{fig:her} outlines stars that have a spatial and PM membership probability $P_\mathrm{mem} > 0.2$. 
Most of these stars --- selected without any CMD information --- tightly hug the isochrone. 
The dashed line shows the blue horizontal branch (BHB) ridgeline from \cite{Bystrom2024} --- no BHB or RRL stars are associated with this system. 
The top-middle panel of Figure~\ref{fig:her} shows the smoothed number density of stars selected along the MIST isochrone, with foreground stars removed using \textit{Gaia} astrometry where available. 
The filtered stars exhibit a strong overdensity $\approx 8\times$ higher than the RMS level of the surrounding background. 
The isochrone-filtered spatial distribution is shown in the bottom-right panel of Figure~\ref{fig:her}, with the best-fitting Plummer model indicated. 
Note that the Plummer model comes from the full unbinned likelihood fit, not the binned data shown in this panel. 

The best-fitting structural parameters for \her{} are listed in Table~\ref{tab:all}. 
The system lies at $d_\odot \approx 100$~kpc ($\mu \approx 20$), consistent with the \textit{Gaia} XP-derived distance of the seed giant $d_\odot = 98 \pm 21$~kpc. 
The angular (azimuthally-averaged) half-light radius of $r_\mathrm{h} \approx 1.5^\prime$ corresponds to a physical half-light radius $r_\mathrm{1/2} \approx 40$~pc. 
The summed membership probabilities yield $\sum P_\mathrm{mem} = 20.7$ brighter than $g < 23.5$. 
We estimate the total luminosity of the system using the forward-modeling method of \cite{Martin2008}, sampling stars along the MIST isochrone with a \cite{Kroupa2001} IMF and varying the total stellar mass until the number of observed members are detected. 
Simulated populations are corrected for the magnitude-dependent detection probability of the LS photometry \citep{Dey2019}. 
Repeating this exercise over thousands of Monte Carlo trials yields a distribution of stellar mass and luminosity. 
We derive a total luminosity $M_\mathrm{V} = -2.9$ for \her{}, corresponding to a total stellar mass of $M_\mathrm{\ast} = 2600\,\msun$, assuming a stellar mass-to-light ratio $M_\ast/L_V = 2$ including remnants. 

\subsection{Pegasus VIII}\label{sec:peg}

The second most prominent structure from our search is seeded by a single metal-poor [Fe/H]~$\approx -1.8$ \textit{Gaia} XP RGB star from our catalog, with a reported distance of $d_\mathrm{\odot} \approx 70 \pm 20$~kpc. 
Several factors immediately raised the significance of this structure. 
Although the seed XP giant has a flagged `unreliable' RV from \textit{Gaia} RVS (due to its faintness at $G \approx 16.5$), the reported RV is $v_\mathrm{hel} = -232 \pm 8$~\kms{}. 
This seed giant has a $G \approx 18.5$ neighbor $0.55^\prime$ away with similar PMs that was observed by the SEGUE survey \citep{Yanny2009}.
The SEGUE/SSPP pipeline \citep{Lee2008} reports a low metallicity [Fe/H]~$\approx -2.7$ and RV $v_\mathrm{hel} = -235 \pm 12$~\kms{} for the neighboring RGB star, consistent with the seed XP giant. 

\begin{figure*}
    \centering
    \includegraphics[width=\linewidth]{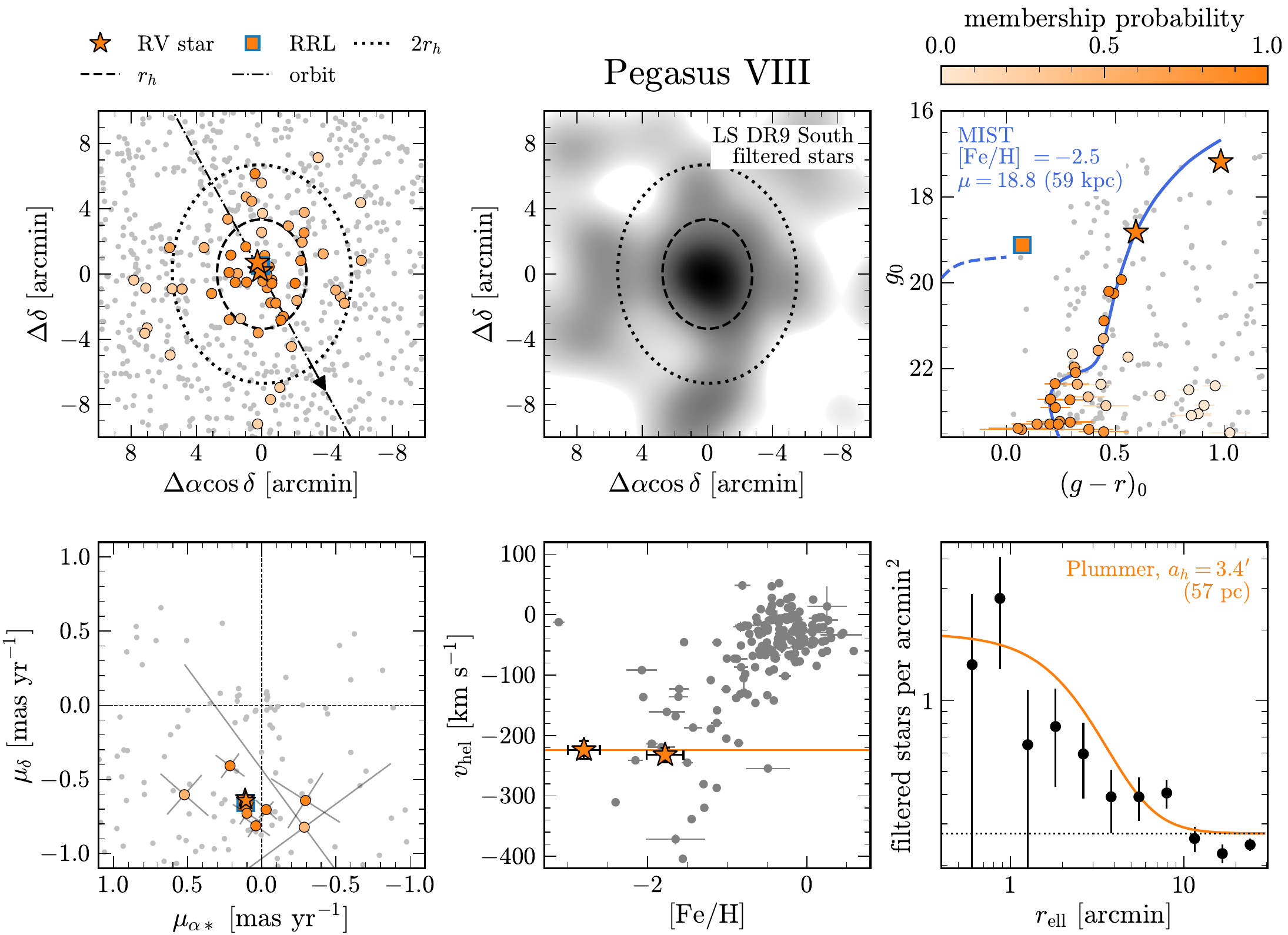}
    \caption{\textbf{Discovery and structure of \peg.} The panels have the same descriptions as in Figure~\ref{fig:her}. 
    The RRL member star is outlined as a square, and the \textit{Gaia} RVS and SEGUE RV members as stars.
    The brightest \textit{Gaia} member lies redder than the isochrone since it is likely a CEMP star, and its XP-inferred metallicity is probably unreliable. 
    The field comparison sample in the bottom-middle panel is drawn from spatially-nearby stars in all of the ground-based spectroscopic surveys used in this work.}
    \label{fig:peg}
\end{figure*}

In close proximity to --- and with near-identical PM as --- these two RV-associated RGB stars lies a pulsating RR Lyrae-type (RRL) star from the Pan-STARRS (PS1; \citealt{Chambers2016}) catalog of \cite{Sesar2017}. 
We note that a Legacy Surveys overdensity at the location of \peg{} is one of the 160 candidates tested against \textit{Gaia} DR4 proper motions by \citet{Wechsler2026a}, 
LSDR11 J2245+3001. The pure-imaging detection was modest; it was one of three candidates that passed one but not both tests designed in that work.
Our discovery of these three bright, co-moving members at similar distance independently motivated a deeper analysis of this candidate. 
This section presents the analysis of this candidate dwarf galaxy, which we tentatively name \peg. 

First, to verify the association between the two brightest giants, we re-examine and re-fit the SEGUE and \textit{Gaia} DR4 RVS spectra of both giants. 
We fit the full-optical SEGUE spectrum with a version of the \texttt{MINESweeper} code \citep{Cargile2020} adapted to fit low-resolution spectra from SDSS-V \citep[see][for details and validation]{Chandra2026a}. 
We use model spectra generated with the latest \texttt{CWC v3.0} model grid (Cargile et al., in prep), and fit the SEGUE spectrum from $3850$--$8900$\,\AA{}. 
This fit yields a metallicity [Fe/H]~$= -2.8 \pm 0.2$ and an RV $v_\mathrm{hel} = -224 \pm 15$~\kms{}, which we adopt as the best available values for \peg{}. 
We cross-correlate a template at this metallicity against the spectrum of the \textit{Gaia} RVS member, the XP RGB star that seeded the discovery. 
Although the SNR of the RVS spectrum is low ($\approx 2$ per pixel), the most significant $\chi^2$ peak is at a similar RV to that reported by the \textit{Gaia} RVS pipeline, and is consistent with the SEGUE companion. 

Second, although the XP giant's catalog metallicity is significantly higher than the SEGUE star's, the metallicities in our XP catalog have not been calibrated in this metal-poor regime. 
Cross-matching this source to the \textit{Gaia} DR4 XP-derived stellar parameter catalog of \cite[][2026b in prep.]{ji_2026_25065851}, we find that this catalog lists a similar metallicity as our XP pipeline albeit with a strong carbon enhancement. 
Motivated by this, we examine the XP spectrum of this source in Figure~\ref{fig:pegspec} (Appendix~\ref{sec:spectra}), finding that the star visually shows strong signatures of carbon enhancement.
Carbon-enhanced metal-poor (CEMP; \citealt{Aoki2007}) stars are common in ultra-faint dwarf galaxies \citep{Placco2014, Frebel2014, Salvadori2015}, and such an enhancement would substantially bias our XP-based metallicity estimate. 
The CEMP nature of this star likely also contributes to its radial velocity being flagged as unreliable by the \textit{Gaia} RVS pipeline. 
Follow-up spectroscopy will be valuable to confidently measure the carbon abundance of this star, and determine whether it is a modestly-enhanced CEMP-no star (commonly found in ultra-faint dwarf galaxies) or a highly-enhanced CEMP-s star (suggesting that a binary companion contributed to the carbon enhancement).

Figure~\ref{fig:peg} summarizes the discovery and characterization of \peg{}. 
The analysis closely follows that described for \her{} in $\S$\ref{sec:her} and shown in Figure~\ref{fig:her}. 
The full catalog \textit{Gaia} stars with high membership probability is presented in Appendix~\ref{sec:members}. 
Given that the system has a confidently-associated RRL member, we fix the system's distance modulus based on the RRL star.
Adopting the RRL absolute magnitude calibration of \cite{Muraveva2018} evaluated at the adopted [Fe/H]~$=-2.8$ metallicity of the SEGUE member yields a distance $d_\odot = 59$~kpc ($\mu = 18.8$). 

Figure~\ref{fig:peg} shows that \peg{} is detected at high confidence in both \textit{Gaia} DR4 and the deeper LS photometry. 
In addition to the two RV member giants and the RRL star, the system hosts 6 lower RGB stars with consistent proper motions in \textit{Gaia} DR4. 
Additionally, its relatively nearby distance brings the main sequence turnoff within the LS magnitude limit, revealing a clear overdensity of turnoff stars at $g_0 \approx 22.5$ when stars are spatially selected near \peg{} (outlined points in the top-right panel of Figure~\ref{fig:peg}). 
Correspondingly, \peg{} stands out as a strong spatial overdensity of isochrone-filtered stars in LS, at $\approx 15\times$ the RMS level of the surrounding background (top-middle panel of Figure~\ref{fig:peg}). 

The structural parameters of \peg{} are jointly fit using the Poisson model described in $\S$\ref{sec:her}, and are summarized in Table~\ref{tab:all}. 
The azimuthally-averaged half-light radius of $r_\mathrm{h} \approx 3^\prime$ corresponds to a physical half-light radius $r_\mathrm{1/2} \approx 50$~pc. 
The summed membership probabilities indicate $\sum P_\mathrm{mem} = 43$ stars brighter than $g < 23.5$. 
The total luminosity of \peg{} is measured to be $M_\mathrm{V} \approx -2.2$, corresponding to a total stellar mass of $M_\ast \approx 1300 \,M_\odot$. 
The spatial distribution in Figure~\ref{fig:peg} suggests that \peg{} hosts a dense core of stars with $r_\mathrm{h} \lesssim 1^\prime$, surrounded by an extended and diffuse stellar population with members out to $r \approx 6^\prime$. 
However, making a more robust measurement of its spatial structure will likely require deeper imaging and/or follow-up spectroscopy to confirm the more extended members. 

\subsection{Achelous}\label{sec:ach}

Once known streams are identified and removed, a single structure stands out prominently in the distribution of stream scores from our search (bottom panel of Figure~\ref{fig:search}). 
This structure contains 35 linked giants from our \textit{Gaia} XP catalog at $d_\odot \approx 17$~kpc with [Fe/H]~$\approx -1.9$, all plausibly lying along the same orbit, forming an extended stellar stream.  
Querying public spectroscopic surveys yields 12 stars with RVs lying along the stream track. 
Motivated by this, we perform a deeper investigation of this stream with \textit{Gaia} DR4 and LS data, and name it \ach{}.

\begin{figure*}
    \centering
    \includegraphics[width=\linewidth]{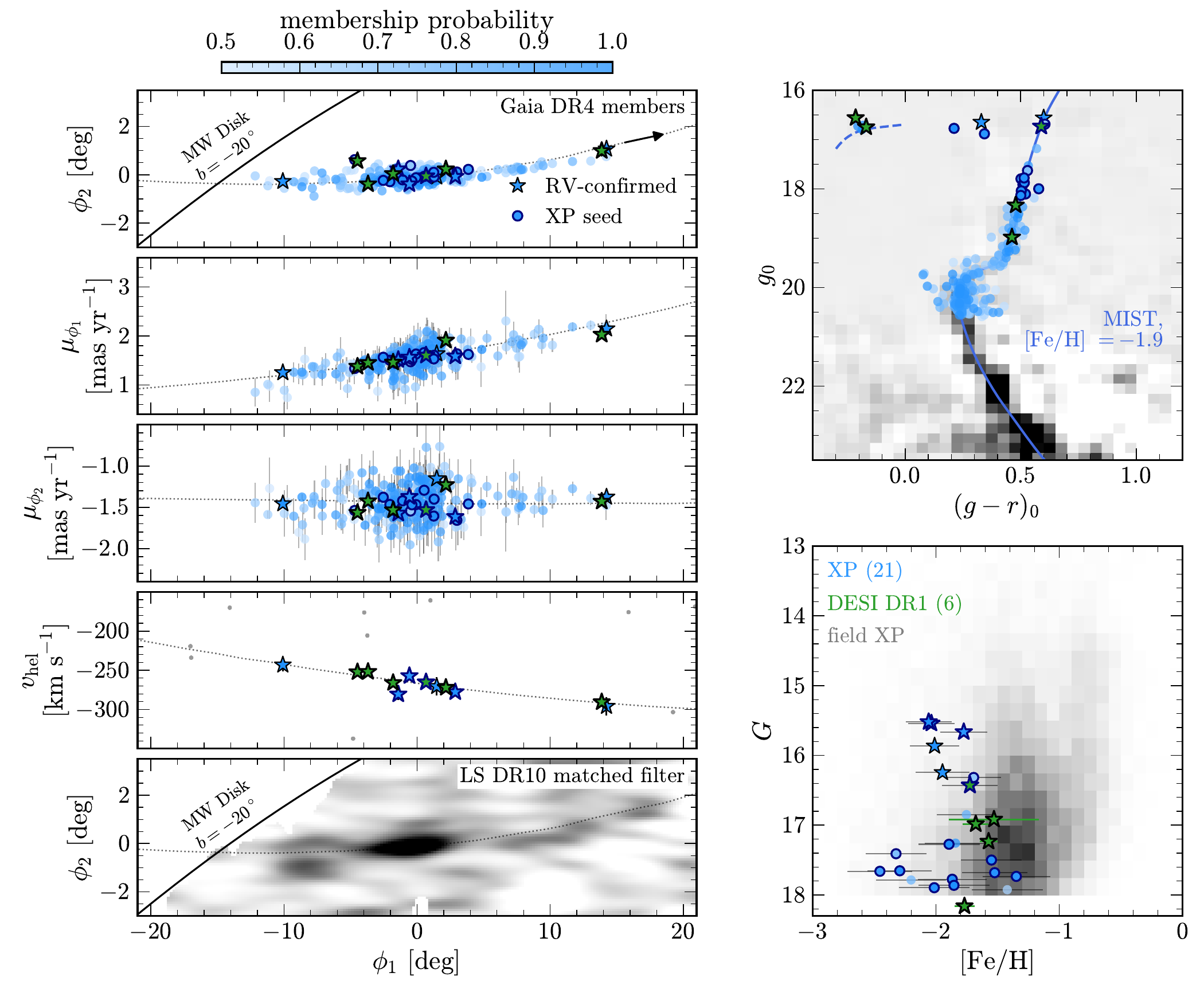}
    \caption{\textbf{Discovery and structure of \ach.} 
    \textbf{Left:} Stream members from \textit{Gaia} DR4 are shown as a function of $\phi_1$ in the left panels on-sky, in proper motions, and radial velocities.
    The bottom panel shows the smoothed density of isochrone-filtered stars in LS imaging.
    \textbf{Top-right:} LS CMD of members. \textit{Gaia} members are shown as points. The histogram shows the background-subtracted Hess diagram of stars on the stream track ($-4.8^\circ<\phi_1<5.5^\circ$, $|\Delta\phi_2|<0.5^\circ$), revealing the main sequence of \ach{} below the \textit{Gaia} limit. 
    \textbf{Bottom-right:} Metallicity and magnitude distribution of members from \textit{Gaia} XP and DESI DR1, with the distribution of field background stars shown for comparison. 
    }
    \label{fig:ach}
\end{figure*}

Figure~\ref{fig:ach} showcases the discovery and structure of the \ach{} stream. The left panels show the member stars in a great circle $\phi_1,\phi_2$ frame fitted to align with the XP members that defined the stream\footnote{This great-circle frame has its pole at $(\ell,b) = (100.41^\circ, 60.88^\circ)$, with the origin at $(\ell,b) = (65.59^\circ, -24.57^\circ)$ and $\phi_1$ increasing along the direction of orbital motion.}. 
The RV members and \textit{Gaia} XP giant seeds are indicated. 
We build a simple membership probability model similar to that described in $\S$\ref{sec:her}, albeit adapted as a function of $\phi_1$ along the stream. 
The phase-space coordinates of the tentative stream members are averaged to derive the `progenitor' coordinates for the stream, since no intact progenitor is detected. 
The mean track of the stream is generated by running a particle-spray stream simulation with \texttt{agama} \citep{Vasiliev2019}, using the algorithm of \cite{Chen2025}. 
We use our fiducial MW+LMC potential for this, finding that the stream track is negligibly affected by variations in the potential model. 
Once the stream track is defined as a function of $\phi_1$, stream memberships are calculated using Gaussian distributions at each $\phi_1$ in the space of $\phi_2$, along-stream and across-stream proper motions, and parallaxes. 
The CMD model is Gaussian in color around a [Fe/H]~$=-1.9$ MIST isochrone weighted by the \cite{Kroupa2001} IMF. 
The background model is estimated using side-band regions offset along the stream, fitting a kernel density estimate in these spaces. 
The resulting distribution of \textit{Gaia} stars with $P_\mathrm{mem} > 0.5$ is shown in Figure~\ref{fig:ach}. 
The full catalog \textit{Gaia} stars with high membership probability is presented in Appendix~\ref{sec:members}. 

The region around \ach{} also has deep imaging from the LS \citep{Dey2019}.
Using \textit{Gaia} parallaxes and proper motions to filter out foreground stars where available, we calculate the background-subtracted Hess diagram (CMD) of \ach{} by subtracting the CMD of $1^\circ$--$4^\circ$ side-band regions from that of the stream's core ($-4.8^\circ<\phi_1<5.5^\circ$, $|\Delta\phi_2|<0.5^\circ$). 
The resulting Hess diagram is shown in the upper-right panel of Figure~\ref{fig:ach}, with the \textit{Gaia} members overlaid as points.
LS reveals a clear continuation of main sequence stars along the \ach{} stream. 
Filtering stars that lie close to this isochrone (and removing foreground stars with \textit{Gaia} astrometry where available), we plot the smoothed spatial density of these stars in the lower-left panel of Figure~\ref{fig:ach}. 
The filtered stars show a clear excess at the core location of \ach{}, with the faint extended tails also being visible at low significance. 

The morphology of \ach{} is quite interesting: a dense $10^\circ$ long core flanked by thin, extended tails that form the full $24^\circ$ stream. 
The $10^\circ$ length spanned by the central core corresponds to a physical length of $\approx 3$~kpc measured along its track, whereas the full physical length of the extended stream is $7.6$~kpc. 
In addition to the \textit{Gaia} members and faint overdensity in LS, spectroscopic members on either end of the stream increase our confidence in the extended tails. 

\ach{} is a relatively narrow stream with Gaussian $\sigma_{\phi_2} \approx 0.2^\circ$, implying a physical width of $w \approx 56$~pc. 
Although the distribution of the extended tails appears asymmetric around the core, the stream at $\phi_1 \lesssim -10^\circ$ starts to intersect with the Galactic disk ($b \approx -20^\circ$), making it challenging to confidently identify member stars. 
There are $\approx 270$ member stars in the \textit{Gaia} dataset. 
Integrating the isochrone with a \cite{Kroupa2001} IMF (using a similar method as \citealt{Martin2008}) this richness suggests a total luminosity of $M_\mathrm{V} \approx -4.5$, and a total stellar mass of $M_\ast \approx 1.1 \times 10^4\,M_\odot$. 

\section{Discussion}\label{sec:discuss}

\subsection{The Trio in Context}

\begin{figure*}
    \centering
    \includegraphics[width=\linewidth]{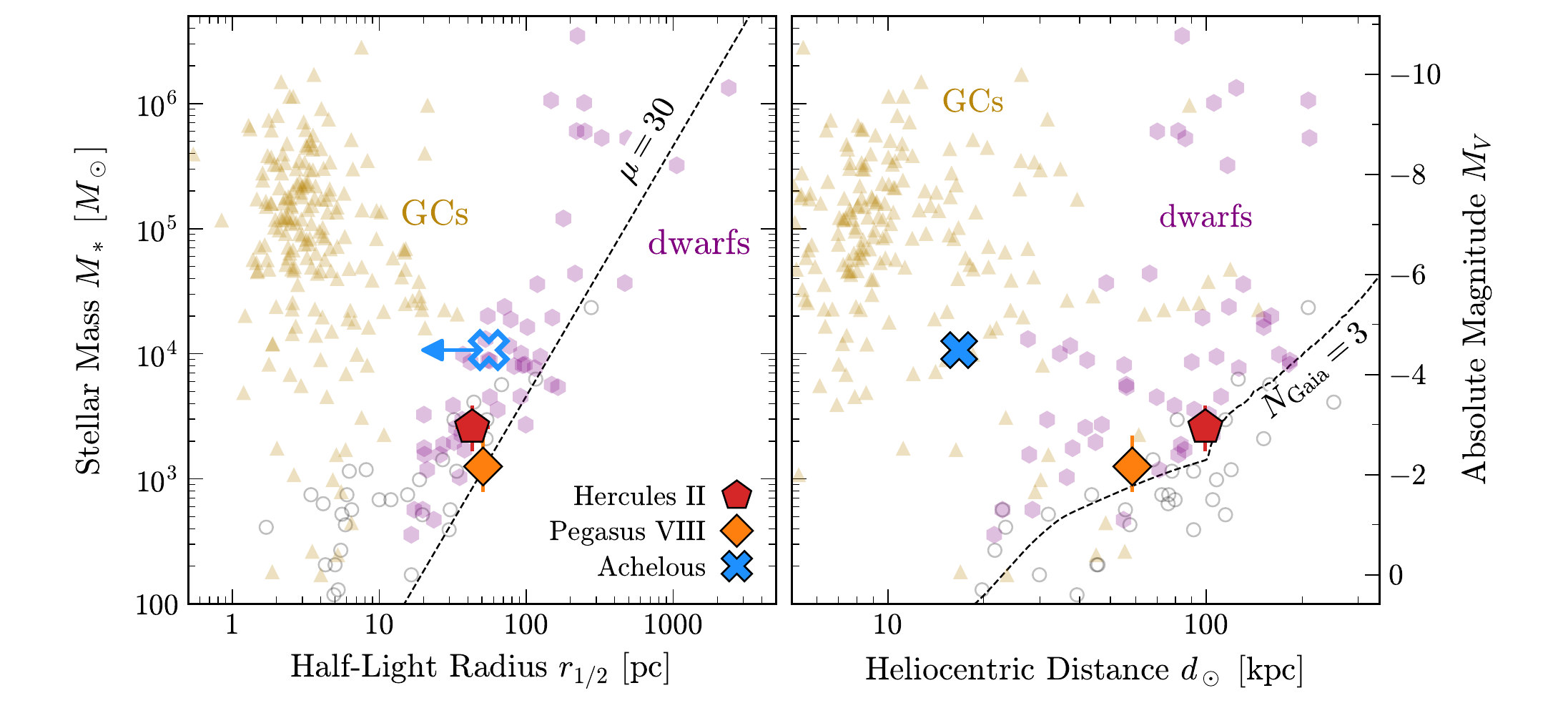}
    \caption{\textbf{Our systems in the context of known dwarf galaxies and globular clusters.} 
    \textbf{Left:} Stellar masses and half-light radii of the systems presented here. 
    Confirmed dwarf galaxies are shown as purple hexagons, globular clusters as gold triangles, and systems with ambiguous classifications as open circles \citep{Pace2025}. 
    Since stream widths are typically much broader than the half-light radii of their progenitors, \ach{} is shown as an upper limit on its progenitor's size. The dashed line indicates a surface brightness of $\mu = 30$\,mag\,arcsec$^{-2}$. 
    \textbf{Right:} Stellar masses and heliocentric distances. Stellar populations above the dashed line are expected to produce $> 3$ \textit{Gaia}-detectable $G < 20.5$ stars according to a metal-poor MIST isochrone and the \cite{Kroupa2001} IMF. 
    }
    \label{fig:sizemass}
\end{figure*}

Figure~\ref{fig:sizemass} contextualizes \her{} and \peg{} against the population of known dwarf galaxies and globular clusters compiled by \cite{Pace2025}. 
Systems with ambiguous classifications are shown as open circles. 
The left panel of this figure shows the intrinsic properties of the galaxies in the size--mass plane, with corresponding total luminosities%
\footnote{We note that the \cite{Martin2008} method estimates the expected total luminosity of a stellar population that contains the number of detected stars within our magnitude limits. 
Since our search preferentially selects systems with luminous RGB stars, their actual integrated luminosities will tend to be higher than the \cite{Martin2008} estimate. 
Summing the light of the stars detected in LS (weighted by their membership probability $P_\mathrm{mem}$), and adding unseen light from the isochrone below the LS magnitude limit, yields an integrated $M_V = -3.7$ for \her{} and $M_V = -3.0$ for \peg{}. 
Nevertheless, the \cite{Martin2008} estimate is the more appropriate one to determine the total stellar mass --- since it does not depend on the random chance of these systems hosting luminous giants at a given time --- and is the value we report in Table~\ref{tab:all}.}%
indicated on the right axis. 
Based on their stellar mass, physical size, and low metallicity ([Fe/H]~$\approx-2.7$ and $-2.8$ respectively), we classify \her{} and \peg{} as dwarf galaxies. 
With absolute magnitudes of $M_\mathrm{V} \approx -2.9$ and $M_\mathrm{V} \approx -2.2$ respectively, and physical sizes of $40$--$50$~pc, \her{} and \peg{} are among the faintest dwarf galaxies known around the MW. 
\peg{} is a particular outlier due to its low surface brightness (within its half-light radius) of $\mu \approx 30$\,mag\,arcsec$^{-2}$. 
It is the least luminous of all known galaxies at similar surface brightness (Crater~II, Tucana~IV, Virgo~IV, Antlia~II, Tucana~II, and Bo\"otes~III).

The right panel of Figure~\ref{fig:sizemass} shows our systems in the space of stellar mass and heliocentric distance. 
The dashed line shows the locus of stellar populations that would produce $3$ stars confidently detectable by \textit{Gaia} ($G < 20.5$), as predicted by a metal-poor MIST isochrone and the \cite{Kroupa2001} IMF. 
Both \her{} and \peg{} lie at the detection frontier of confirmed dwarf galaxies around the MW (purple points).
Most fainter systems have ambiguous classifications (open points), and are predominantly ultra-faint compact stellar systems \citep[e.g.,][]{Cerny2026a}. 
\her{} and \peg{} therefore demonstrate the utility of kinematic search techniques to discover faint and diffuse dwarf galaxies that may be missed by photometric surveys. 

\begin{figure}
    \centering
    \includegraphics[width=\linewidth]{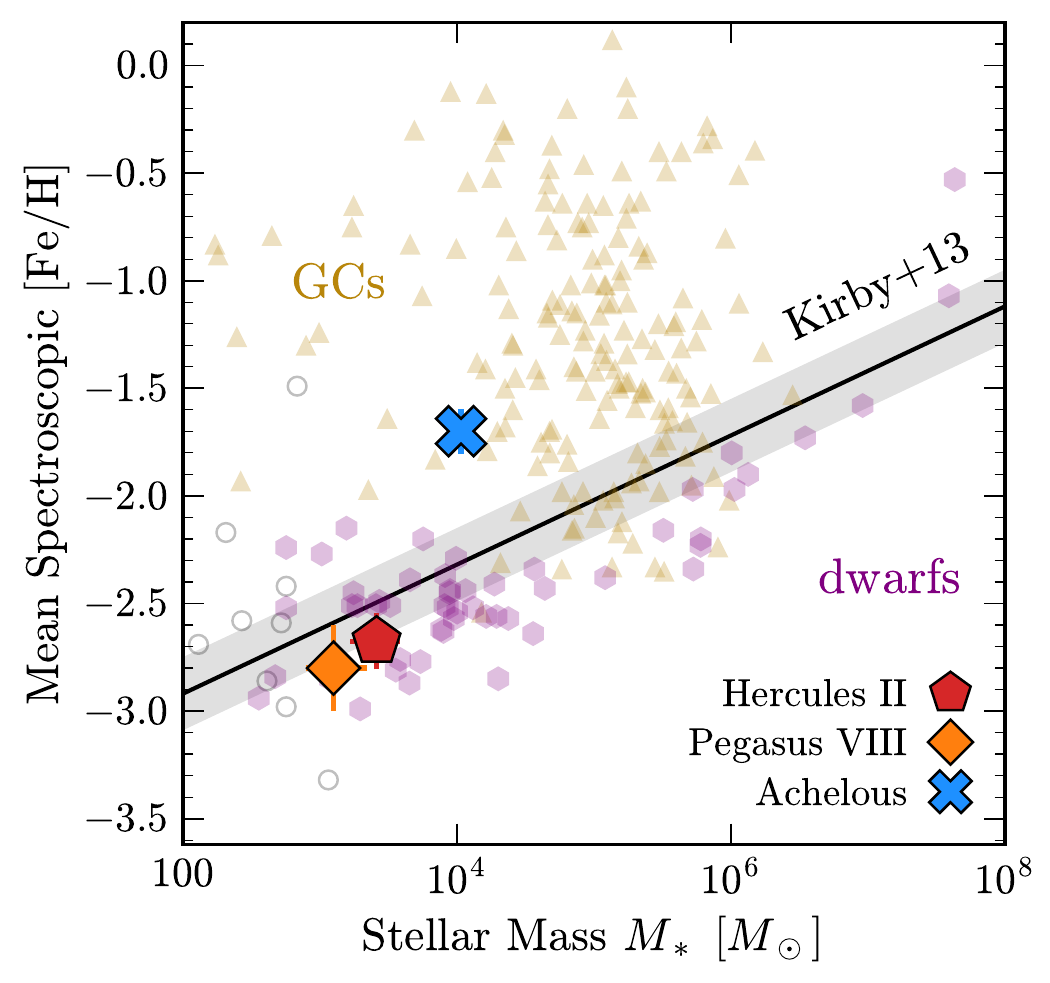}
    \caption{\textbf{The mass--metallicity relation (MZR) of dwarfs and globular clusters.} \her{} and \peg{} lie on the dwarf galaxy MZR of \cite{Kirby2013}, whereas the relatively high metallicity of \ach{} suggests a GC origin.}
    \label{fig:mzr}
\end{figure}

Figure~\ref{fig:mzr} shows the total stellar mass of the systems identified here against their mean spectroscopic metallicities\footnote{For \peg{} this is the metallicity of the sole SEGUE member.}, compared to known systems compiled by \cite{Pace2025}. 
The mass--metallicity relation (MZR) for dwarf galaxies measured by \cite{Kirby2013} is shown for comparison. 
Although their tentative metallicities are based on small samples from public spectroscopic surveys, both \her{} and \peg{} lie on the expected MZR for dwarf galaxies. 
Figure~\ref{fig:mzr} also shows the implied stellar mass (assuming complete membership in \textit{Gaia}) and metallicity of \ach{}. 
\ach{} lies well off the MZR for dwarf galaxies, and the \textit{Gaia} sample would need to be incomplete by a factor of $\approx 100$ to bring \ach{} onto the MZR. 
Combined with its relatively narrow physical width ($\sigma_\mathrm{\phi_2} \approx 56$~pc) that is similar to other GC streams \citep{Bonaca2025}, we conclude that \ach{} likely originates from a GC progenitor. 
This is also consistent with the lack of any significant metallicity spread observed in its brighter spectroscopic members (Figure~\ref{fig:ach}; \citealt{Willman2012}).
Recent simulations of GC streams have predicted a large number of undiscovered streams in the distant MW \citep{Pearson2024, PANITHANPAISAL2025}, and the discovery of \ach{} in close projection to the MW disk is a promising step towards uncovering this population. 

\begin{figure}
    \centering
    \includegraphics[width=\linewidth]{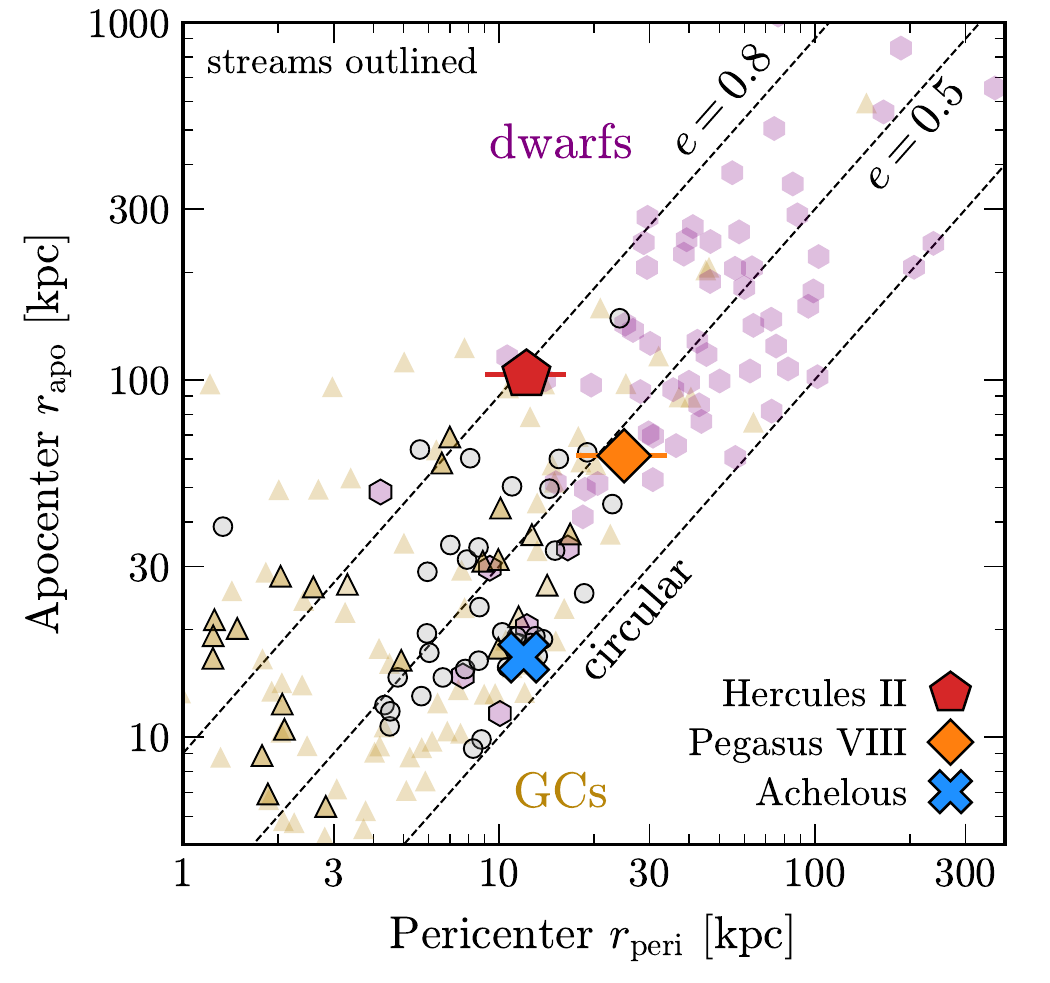}
    \includegraphics[width=\linewidth]{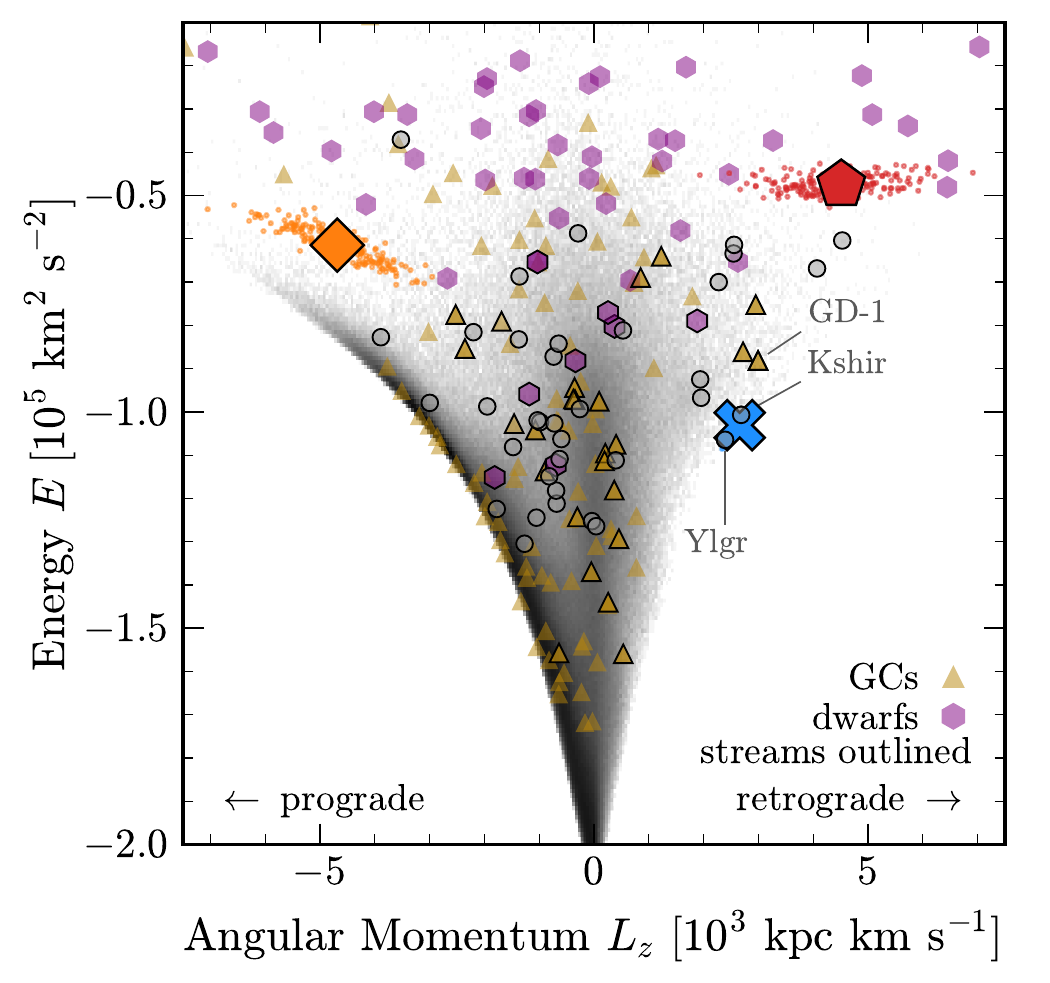}
    \caption{\textbf{Orbital properties of our systems compared to known dwarf galaxies, globular clusters, and stellar streams.} 
    \textbf{Top:} Orbital pericenters and apocenters, highlighting the eccentric orbit of \her{}.
    \textbf{Bottom:} Total orbital energy and azimuthal angular momentum, integrals of motion that retain a memory of past merger events.}
    \label{fig:orbits}
\end{figure}

Figure~\ref{fig:orbits} summarizes the orbital properties of the three systems presented here, compared to known dwarf galaxies, clusters, and stellar streams (outlined in black). 
The top panel of Figure~\ref{fig:orbits} shows orbital pericenters and apocenters calculated in our fiducial MW potential with an LMC component. 
The highly eccentric ($e \approx 0.8$) orbit of \her{} is immediately apparent, with the system plunging to $r_\mathrm{peri} \approx 12$~kpc on its most recent pericenter. 
The small pericenter suggests that \her{} should undergo a substantial tidal field close to the MW's disk, making it valuable for future work to search for signatures of tidal disruption like stripped stars. 
Only Bo\"otes~III has a smaller pericenter and a larger apocenter among the known dwarfs, and it is thought to be actively undergoing tidal disruption into the Styx stream \citep{Grillmair2009, Carlin2018, Li2026}.

The bottom panel of Figure~\ref{fig:orbits} shows the distribution in the space of total energy and angular momentum ($E$--$L_Z$).
These are integrals of motion that are approximately conserved even after a population becomes phase-mixed, and consequently preserve a dynamical memory of past merger events. 
The total orbital energies broadly correspond to the apocenter radii of these systems.
Neither the positions or orbital properties of either dwarf suggest an association with the LMC's system of satellites \citep[e.g.,][]{Patel2020}. 
\peg{} lies on a relatively prograde orbit, with a shared sense of rotation as the MW disk. 
\her{} and \ach{} have retrograde orbits, counter to the MW disk. 
This is unsurprising for \her{}, since known dwarf galaxies occupy a wide range of angular momenta. 
However, the majority of GCs and streams at orbital radii comparable to \ach{} have either radial or prograde orbits. 

The region of the $E$--$L_Z$ diagram occupied by \ach{} is typically associated with debris from the Sequoia galaxy, an ancient retrograde merger event that deposited a distinct chemodynamical population in the MW's stellar halo \citep{Myeong2019, Naidu2020, Bonaca2020c}. 
\ach{} lies close to several other known streams in this space, particularly Ylgr, Kshir, and GD-1. 
The [Fe/H]~$= -1.7$ metallicity of \ach{} is similar to the [Fe/H]~$\approx -1.6$ metallicity distribution of Sequoia stars, strengthening the association. 
The strongly retrograde orbit strongly supports an accreted origin for \ach{}, and we classify \ach{} as a GC stream accreted into the MW, most plausibly with the Sequoia merger.

\subsection{Implications and Future Work}

The new systems presented here highlight the utility of kinematic searches to identify faint, diffuse structures that even deep photometric surveys might miss. 
Even a single bright RGB star, if confidently identified, can be used as a seed to identify its underlying stellar population. 
The three systems discovered in this work were, to some extent, all hiding in plain sight: \her{} hosts 6 comoving giants in \textit{Gaia} DR4 of which 3 have DESI spectroscopy, \peg{} is relatively nearby at $d_\odot \approx 60$~kpc, and \ach{} hosts dozens of \textit{Gaia}-detected giants. 
It is unsurprising that these systems all lie closer to the MW disk than most previous discoveries, since the kinematic search is particularly powerful at filtering away nearby contaminant stars from the disk. 
All discoveries here also relied on public data from ground-based wide-field spectroscopic surveys (DESI DR1 for \her{} and \ach{}, SEGUE for \peg{}) to boost their significance and confirm their nature. 

Our search and confirmation methods are naturally biased towards systems with well-populated red giant branches, so more careful work will be required to quantify the detection efficiency and place constraints on the overall population of satellite galaxies around the MW. 
Regardless, it is notable that both \her{} and \peg{} have apparent magnitudes $m_V \approx 17$. 
The search footprint of our seed XP giants ($|b| > 20^\circ$, far from the Magellanic Clouds, $35 < d_\odot/\mathrm{kpc} < 150$) contains 11 previously known dwarfs fainter than $m_V = 16$, of which only 5 host XP RGB seeds, with our full pipeline recovering 2 of those: Horologium~I and Phoenix~II. 
Our entire RGB-based search therefore recovers $\approx 1/5$ of the dwarf population within this footprint. 
If our candidates are confirmed, and if the detection efficiency of previously-known satellites is representative of the undiscovered population, our discovery of two new galaxies would suggest that $\sim 10$ additional satellites with $m_V > 16$ and $d_\odot/\mathrm{kpc} < 150$ remain undetected within our search footprint. 
This estimate is quite uncertain given our small sample, and considering the markedly different selection functions of previous searches.

The bias towards luminous RGB members also makes our systems particularly promising for future spectroscopic observations to characterize them in more detail. 
For example, the upcoming Via Survey \citep{Via2026} can deliver precise RVs and metallicities for $\approx 11$ ($\approx 21$) members in \her{} (\peg{}) with one night of observing time each. 
Although we have classified these systems as galaxy candidates here on the basis of their size and metallicity, follow-up spectroscopy will be essential to confirm their nature as galaxies by measuring their velocity and/or metallicity dispersions \citep{Willman2012}.  
The wide $1^\circ$ Via field of view can also efficiently search for extra-tidal stars, for example testing whether \her{}'s eccentric orbit has induced detectable signatures of tidal disruption (Figure~\ref{fig:orbits}). 

In addition to their utility in understanding our galaxy's accretion history, dwarf galaxies and stellar streams are particularly powerful tracers of dark matter (DM) substructure around the MW \citep[e.g.,][]{Strigari2008, Bullock2017, Bonaca2019, Nadler2021, Nguyen2026, Nadler2026, Nadler2026b, Nibauer2026a, Chandra2026}. 
Measuring the velocity dispersions of \her{} and \peg{} will be valuable to characterize the DM halos in which they are presumed to reside. 
On the other hand, the short physical length and inner-halo orbit of \ach{} make it a sub-optimal `detector' of DM substructure \citep[e.g.,][]{Lu2026, Chandra2026}.
However, its close encounters with the MW disk could make its detailed structure sensitive to past variations in the Galactic potential like a tilting disk \citep[e.g.,][]{Nibauer2024, Nibauer2025b}.

We have presented here the strongest candidates from our kinematic search for substructures around \textit{Gaia} DR4 giants, all three of which stand out above the bulk of the null candidates once known structures are removed (Figure~\ref{fig:search}). 
Additional real structures are likely present in our search, which are either just below our detection thresholds or best detected with a different statistic or strategy. 
Whereas we have focused on structures around luminous RGB stars, complementary searches could use RRL or BHB stars as seeds too.  
Given the power of wide-field spectroscopy in confirming all the systems presented here, it will be valuable to directly search for comoving structures in spectroscopic surveys \citep[e.g.,][]{Chandra2022, Aganze2025} like 4MOST \citep{deJong2019}, WEAVE \citep{Jin2024}, and SDSS-V \citep{Kollmeier2025, Chandra2026a}. 

\section{Conclusions}\label{sec:conclude}
We construct a sample of luminous red giant stars out to $\sim 150$~kpc based on astrometry and low-resolution `XP' spectroscopy from \textit{Gaia} DR4, and use these giants as seeds to kinematically search for comoving substructures around them.
In addition to recovering a wide variety of known dwarf galaxies, clusters, and stellar streams, we discover three new stellar systems around the MW: the ultra-faint dwarf galaxy candidates \her{} and \peg{}, and the \ach{} stellar stream (Figure~\ref{fig:sky}; Table~\ref{tab:all}). 

\begin{itemize}
    \item \her{} is an ultra-faint ($M_\mathrm{V} \approx -2.9$, $M_\mathrm{\ast} \approx 2600\,M_\odot$, $r_{1/2} \approx 40$~pc) dwarf galaxy candidate at $d_\odot \approx 100$~kpc (Figure~\ref{fig:her}). 
    It hosts three spectroscopic RV members from the DESI survey with a mean metallicity [Fe/H]~$\approx -2.7$. 

    \item \peg{} is a diffuse ultra-faint ($M_\mathrm{V} \approx -2.2$, $M_\mathrm{\ast} \approx 1300\,M_\odot$, $r_{1/2} \approx 50$~pc) dwarf galaxy candidate at $d_\odot \approx 60$~kpc (Figure~\ref{fig:peg}). 
    It hosts an RRL star and two spectroscopic RV members from SEGUE and \textit{Gaia} RVS.
    The SEGUE star has a metallicity [Fe/H]~$\approx -2.8$, and the \textit{Gaia} XP spectrum of the RVS member indicates that it is a carbon-enhanced metal-poor star. 

    \item \ach{} is a $24^\circ$ long stellar stream at $d_\odot \approx 17$~kpc with a dense $10^\circ$ long core, hidden near the Galactic disk in projection (Figure~\ref{fig:ach}). It hosts over a dozen luminous \textit{Gaia} XP giants, 12 members with RVs, $\approx 270$ members in \textit{Gaia}, and a clear main sequence continuation in deep LS imaging. 
    
    \item \her{} has a typical physical size for ultra-faint dwarf galaxies at comparable stellar mass, and \peg{} is among the most extended known dwarfs at its luminosity with a surface brightness $\mu \approx 30$\,mag\,arcsec$^{-2}$ (Figure~\ref{fig:sizemass}). 
    With mean metallicities [Fe/H]~$= -2.7$ and $-2.8$ respectively, \her{} and \peg{} lie on the mass--metallicity relation (MZR) of known dwarf galaxies (Figure~\ref{fig:mzr}). \ach{} is substantially more metal-rich than dwarf galaxies with similar stellar masses. 

    \item The extended physical size and low metallicity of \her{} and \peg{} suggest that both these systems are dwarf galaxies, whereas the narrow width and relatively high metallicity of \ach{} suggest a globular cluster progenitor for the stream. 
    \her{} has an eccentric, retrograde orbit that brings it within $\approx 12$~kpc of the MW at pericenter, implying that it may be undergoing tidal disruption (Figure~\ref{fig:orbits}).
    \ach{} is also on particularly retrograde orbit, suggesting that it may have been accreted into the MW from the Sequoia merger event. 

    \item Our search technique is most sensitive to satellites that contain rare, luminous RGB stars with reliable \textit{Gaia} XP spectra, and only recovers $\approx 20\%$ of known dwarf galaxies fainter than $m_V > 16$ within the $d_\odot < 150$~kpc search footprint. 
    The discovery of two new candidate galaxies therefore suggests the presence of $\sim 10$ more ultra-faint satellites hiding in the same search volume. 
    
\end{itemize}

These discoveries demonstrate the utility of luminous red giants to discover and characterize diffuse, co-moving substructures with \textit{Gaia} DR4 spectroscopy and astrometry, in concert with wide-field spectroscopic surveys.
Future searches in existing and upcoming surveys will likely discover additional faint MW companions lurking in the Galactic outskirts. 

\begin{acknowledgments}

This project was developed in part at the 2026 Gaia Data Release 4 Warm-up and Hack days hosted by the MIT Kavli Institute for Astrophysics and Space Research, the MIT Department of Earth, Atmospheric, and Planetary Sciences, and the Center for Astrophysics $|$ Harvard \& Smithsonian in Cambridge, MA.
Support for this work was provided by NASA through the NASA Hubble Fellowship grant HST-HF2-51600.001-A awarded by the Space Telescope Science Institute, which is operated by the Association of Universities for Research in Astronomy, Incorporated, under NASA contract NAS5-26555.

This work has made use of data from the European Space Agency (ESA) mission {\it Gaia} (\url{https://www.cosmos.esa.int/gaia}), processed by the {\it Gaia} Data Processing and Analysis Consortium (DPAC, \url{https://www.cosmos.esa.int/web/gaia/dpac/consortium}). Funding for the DPAC has been provided by national institutions, in particular the institutions
participating in the {\it Gaia} Multilateral Agreement.

This research used data obtained with the Dark Energy Spectroscopic Instrument (DESI). DESI construction and operations is managed by the Lawrence Berkeley National Laboratory. This material is based upon work supported by the U.S. Department of Energy, Office of Science, Office of High-Energy Physics, under Contract No. DE–AC02–05CH11231, and by the National Energy Research Scientific Computing Center, a DOE Office of Science User Facility under the same contract. Additional support for DESI was provided by the U.S. National Science Foundation (NSF), Division of Astronomical Sciences under Contract No. AST-0950945 to the NSF’s National Optical-Infrared Astronomy Research Laboratory; the Science and Technology Facilities Council of the United Kingdom; the Gordon and Betty Moore Foundation; the Heising-Simons Foundation; the French Alternative Energies and Atomic Energy Commission (CEA); the National Council of Humanities, Science and Technology of Mexico (CONAHCYT); the Ministry of Science and Innovation of Spain (MICINN), and by the DESI Member Institutions: \url{www.desi.lbl.gov/collaborating-institutions}. The DESI collaboration is honored to be permitted to conduct scientific research on I’oligam Du’ag (Kitt Peak), a mountain with particular significance to the Tohono O’odham Nation. Any opinions, findings, and conclusions or recommendations expressed in this material are those of the author(s) and do not necessarily reflect the views of the U.S. National Science Foundation, the U.S. Department of Energy, or any of the listed funding agencies.

The DESI Legacy Imaging Surveys consist of three individual and complementary projects: the Dark Energy Camera Legacy Survey (DECaLS), the Beijing-Arizona Sky Survey (BASS), and the Mayall z-band Legacy Survey (MzLS). DECaLS, BASS and MzLS together include data obtained, respectively, at the Blanco telescope, Cerro Tololo Inter-American Observatory, NSF’s NOIRLab; the Bok telescope, Steward Observatory, University of Arizona; and the Mayall telescope, Kitt Peak National Observatory, NOIRLab. NOIRLab is operated by the Association of Universities for Research in Astronomy (AURA) under a cooperative agreement with the National Science Foundation. Pipeline processing and analyses of the data were supported by NOIRLab and the Lawrence Berkeley National Laboratory (LBNL). Legacy Surveys also uses data products from the Near-Earth Object Wide-field Infrared Survey Explorer (NEOWISE), a project of the Jet Propulsion Laboratory/California Institute of Technology, funded by the National Aeronautics and Space Administration. Legacy Surveys was supported by: the Director, Office of Science, Office of High Energy Physics of the U.S. Department of Energy; the National Energy Research Scientific Computing Center, a DOE Office of Science User Facility; the U.S. National Science Foundation, Division of Astronomical Sciences; the National Astronomical Observatories of China, the Chinese Academy of Sciences and the Chinese National Natural Science Foundation. LBNL is managed by the Regents of the University of California under contract to the U.S. Department of Energy. The complete acknowledgments can be found at \url{https://www.legacysurvey.org/acknowledgment/}.

This research uses services or data provided by the Astro Data Lab, which is part of the Community Science and Data Center (CSDC) Program of NSF NOIRLab. NOIRLab is operated by the Association of Universities for Research in Astronomy (AURA), Inc. under a cooperative agreement with the U.S. National Science Foundation.

All prose in this manuscript is written by the authors.
Anthropic's Claude Opus 5.5 model was used to generate code for this analysis, review the literature, generate \latex{} tables based on data, and proof-read the manuscript. 
The model was also used to vet candidate structures under the guidance of the authors, and was valuable to quickly associate candidates with known structures in the literature. 
No AI-generated prose is used in this manuscript, and the authors are fully responsible for the analysis and results. 

\end{acknowledgments}

\software{\texttt{agama} \citep{Vasiliev2019},
\texttt{astropy} \citep{AstropyCollaboration2013, AstropyCollaboration2018, AstropyCollaboration2022},
\texttt{gala} \citep{gala},
\texttt{matplotlib} \citep{Hunter2007}, 
\texttt{numpy} \citep{Harris2020}, 
\texttt{scipy} \citep{Virtanen2020}
}

\facilities{Gaia, Blanco (DECam), Mayall (MzLS, DESI), Bok (BASS), Sloan (SEGUE), LAMOST, PS1}

\appendix

\section{Spectroscopy of \her{} and \peg{} Members}\label{sec:spectra}

\begin{figure}
    \centering
    \includegraphics[width=\linewidth]{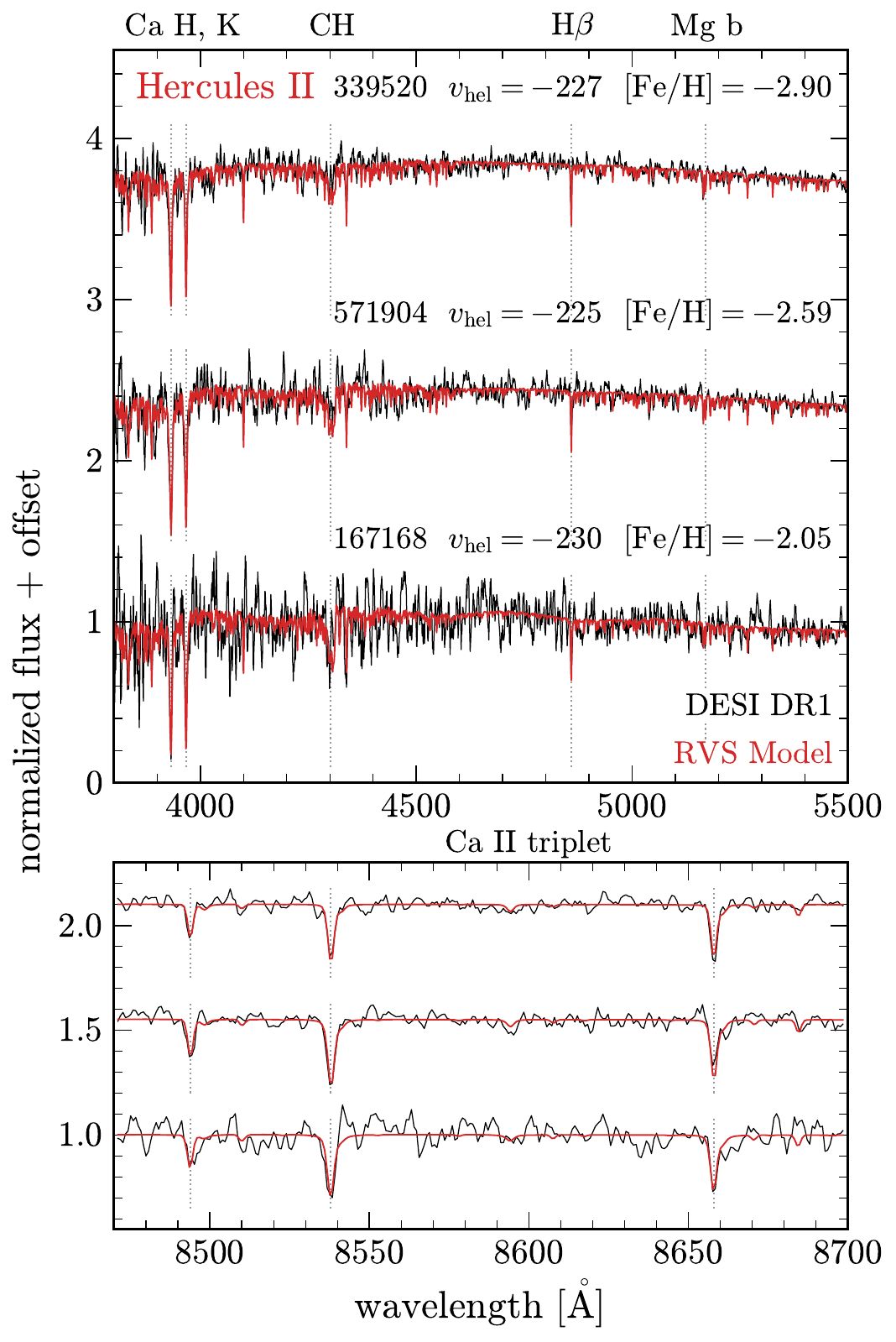}
    \caption{\textbf{DESI DR1 spectra of the three brightest giants in \her{}}. Best-fitting models and parameters from the DESI RVSpecFit pipeline are overlaid for each star, along with the last 6 digits of their \textit{Gaia} DR4 source IDs.}
    \label{fig:herspec}
\end{figure}

Figure~\ref{fig:herspec} shows the public DESI DR1 spectra of the three RV members in \her{}, with the best-fitting template from the DESI RVS pipeline overlaid \citep{DESICollaboration2016, Cooper2023, DESICollaboration2026, Koposov2026}. 
All three stars have reliable spectra with well-measured metallicities and velocities. 
We note that the most metal-rich member also has the noisiest spectra, so we do not claim evidence for a detected metallicity spread in \her{}, despite the observed dispersion of the DESI members being somewhat higher than the formal uncertainties would imply. 

\begin{figure}
    \centering
    \includegraphics[width=\linewidth]{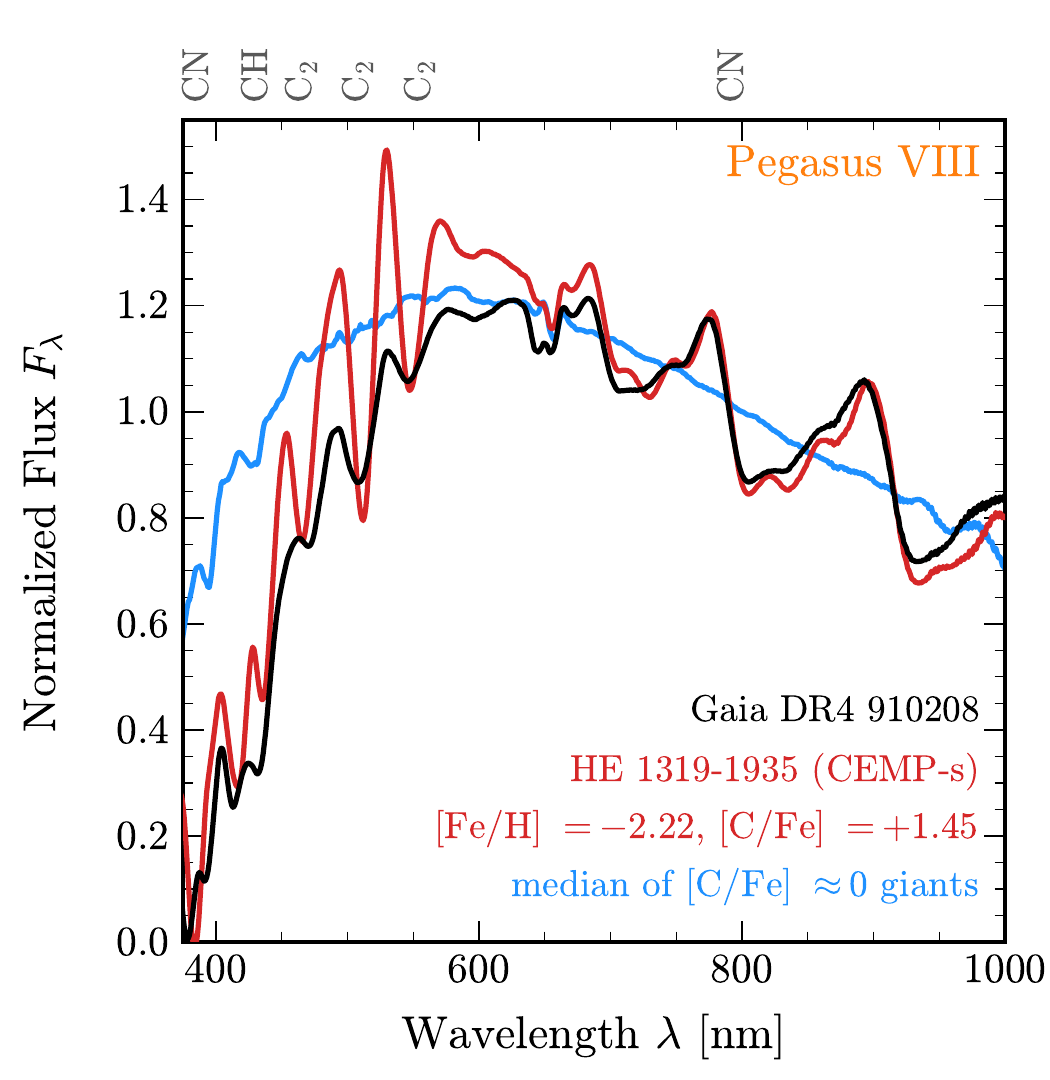}
    \caption{\textbf{\textit{Gaia} XP spectrum of the bright seed RGB star in \peg{}.}
    For comparison, we show the observed spectrum of the carbon-enhanced star HE~$1319-1935$, and the median observed spectrum of $21$ comparison stars at comparable temperature and metallicity with solar carbon-to-iron abundance ratios.
    This \peg{} member exhibits clear signatures of carbon enhancement.}
    \label{fig:pegspec}
\end{figure}

Figure~\ref{fig:pegspec} shows the low-resolution \textit{Gaia} DR4 XP spectrum of the bright seed RGB star in \peg{} (Gaia DR4 1887914378888910208), which our default XP pipeline assigns a relatively high metallicity of [Fe/H]~$\approx -1.8$. 
The observed spectrum shows strong signatures of carbon enhancement, which would render the default pipeline metallicity unreliable. 
The XP-based abundance catalog of \cite{ji_2026_25065851} also marks this star as carbon-enhanced. 
For comparison, we overlay in Figure~\ref{fig:pegspec} the observed XP spectrum of the known carbon enhanced metal-poor (CEMP; \citealt{Aoki2007}) star  HE~$1319-1935$ \citep{Yong2013a, Placco2014}. 
We also show the median spectrum of $21$ [C/Fe]~$\approx 0$ giants drawn from the \cite{Placco2014} and \cite{Yoon2016} compilations. 
Although the comparison CEMP star clearly exhibits somewhat stronger $C_2$ features than the \peg{} giant --- which may be affected by systematic artifacts in the XP spectrum --- it confirms the carbon-enhanced nature of this \peg{} member. 

\clearpage

\section{Membership Catalogs}\label{sec:members}

Table~\ref{tab:members} lists the \textit{Gaia} members with $P_\mathrm{mem} > 0.5$ in \her{}, \peg{}, and \ach{}. 
This table shows a subset of rows, and the full machine-readable table is linked in the table note.

\startlongtable
\begin{deluxetable*}{lrcccll}
\tabletypesize{\footnotesize}
\tablewidth{0pt}
\tablecaption{Gaia DR4 members of Hercules II, Pegasus VIII, and Achelous with $P_{\rm mem}>0.5$. \label{tab:members}}
\tablehead{\colhead{Structure} & \colhead{Gaia DR4 Source ID} & \colhead{$G$} & \colhead{$P_{\rm mem}$} & \colhead{$v_{\rm hel}$} & \colhead{RV source} & \colhead{Flag} \\ \colhead{} & \colhead{} & \colhead{[mag]} & \colhead{} & \colhead{[\kms]} & \colhead{} & \colhead{}}
\startdata
Hercules II & 1338785771963339520 & 17.6 & 1.00 & $-226.1\pm1.9$ & DESI DR1 & XP RGB \\
Hercules II & 1338786420500571904 & 17.8 & 1.00 & $-224.9\pm2.7$ & DESI DR1 & \nodata \\
Hercules II & 1338786214342167168 & 18.8 & 1.00 & $-229.9\pm4.8$ & DESI DR1 & \nodata \\
Hercules II & 1338786179982425088 & 19.3 & 1.00 & \nodata & \nodata & \nodata \\
Hercules II & 1338786179982417152 & 20.2 & 1.00 & \nodata & \nodata & \nodata \\
Pegasus VIII & 1887914378888910208 & 16.5 & 0.99 & $-232.3\pm11.7$ & Gaia DR4 RVS (re-fit) & XP RGB \\
Pegasus VIII & 1887914447608395136 & 18.5 & 1.00 & $-224.0\pm15.0$ & SEGUE (re-fit) & \nodata \\
Pegasus VIII & 1887914447608390784 & 19.2 & \nodata & \nodata & \nodata & RRL \\
Pegasus VIII & 1887908640812586880 & 19.6 & 0.99 & \nodata & \nodata & \nodata \\
Pegasus VIII & 1887916131235655808 & 19.8 & 0.90 & \nodata & \nodata & \nodata \\
Achelous & 1771949991315047168 & 15.5 & 1.00 & $-277.7\pm5.7$ & Gaia DR4 RVS & XP RGB \\
Achelous & 1759247642717052160 & 15.5 & 0.99 & $-280.5\pm7.6$ & Gaia DR4 RVS & XP RGB \\
Achelous & 1747328627434144384 & 15.7 & 0.96 & $-257.2\pm4.9$ & Gaia DR4 RVS, LAMOST DR11 & XP RGB \\
Achelous & 1749865303839168000 & 15.9 & 0.99 & $-243.2\pm7.9$ & Gaia DR4 RVS & \nodata \\
Achelous & 1783013483471896064 & 16.2 & 0.98 & $-295.9\pm11.7$ & Gaia DR4 RVS & \nodata
\enddata
\tablecomments{The five brightest members of each structure; the full table is available in machine-readable form at \dataset[doi:10.5281/zenodo.25467660]{https://doi.org/10.5281/zenodo.25467660}.}
\end{deluxetable*}

\clearpage

\bibliography{chandra,bib}
\bibliographystyle{aasjournal}

\end{document}